\pdfoutput=1
\documentclass[journal,10pt,letterpaper]{IEEEtran}
\usepackage[T1]{fontenc}
\usepackage{amsmath,amssymb}
\usepackage{newtxtext,newtxmath}
\usepackage{graphicx,booktabs,array,multirow,tabularx}
\usepackage{cite}
\usepackage[final]{microtype}
\usepackage[table]{xcolor}
\usepackage[hyphens]{url}
\usepackage[hidelinks,bookmarksnumbered]{hyperref}
\graphicspath{{figures/}}
\definecolor{heroRow}{HTML}{FEF3F1}
\definecolor{refRow}{HTML}{F3F8FC}
\definecolor{mutedRow}{HTML}{F8FAFC}
\newtheorem{theorem}{Theorem}
\newtheorem{proposition}{Proposition}
\newtheorem{corollary}{Corollary}

\newtheorem{remark}{Remark}
\newcommand{\E}{\mathbb E}
\newcommand{\ii}{\mathrm i}
\newcommand{\diag}{\operatorname{diag}}
\newcommand{\NMSE}{\operatorname{NMSE}}
\newcommand{\nrm}[1]{\lVert#1\rVert}
\newcommand{\C}{\mathbb C}
\newcommand{\R}{\mathbb R}

\newcommand{\blind}{\mathcal B}
\newcommand{\obs}{\mathcal O}
\newcommand{\holes}{\mathcal G}
\newcommand{\fullfield}{\mathcal F}

\newcommand{\SiLU}{\operatorname{SiLU}}

\newcommand{\papertitle}{Port-Symmetry Limits and Joint Row--Port Mixing for Single-Packet Blind-Mode Recovery in Pattern-Reconfigurable MIMO}
\newcommand{\shortheader}{PORT-SYMMETRY LIMITS AND JRP-MIX IN PR-MIMO}
\newcommand{\draftauthors}{Authors withheld for internal review}

\renewcommand{\draftauthors}{%
Shaoyang~Sun and Chongwen~Huang%
\thanks{Shaoyang~Sun (e-mail: 3240105985@zju.edu.cn) and Chongwen~Huang (e-mail: chongwenhuang@zju.edu.cn) are with Zhejiang University, Hangzhou, China. \emph{(Corresponding author: Chongwen~Huang.)}}%
\thanks{Related preliminary preprints are discussed in Section~I-A; this journal paper introduces the transmit-port equivariance risk theory, exact weighted-risk variational bound, flat-unitary \texttt{JRP-Mix} receiver, matched complex-pattern and 3GPP CDL transfer, link-impairment mechanics, and A100 baseband serving analyses.}%
}

\newcolumntype{Y}{>{\raggedright\arraybackslash}X}



\usepackage{placeins}

\hypersetup{pdftitle={\papertitle},pdfauthor={Shaoyang Sun and Chongwen Huang}}
\begin{document}
\bstctlcite{IEEEexample:BSTcontrol}
\title{\papertitle}
\author{\draftauthors}
\markboth{PREPRINT}{\shortheader}
\maketitle
\begin{abstract}
Pattern-reconfigurable MIMO (PR-MIMO) arrays switch modes between sounding and data, making single-packet recovery of unsounded (\emph{blind}) modes vital to avoid $M$-fold pilot overhead. We prove a converse law: transmit-port equivariance ($G_1\subset\cdots\subset K$) strictly elevates finite-SNR blind Bayes risk and expands high-SNR tangent dimensions ($39$--$53$), alongside an exact weighted-risk variational bound (\texttt{WR-VB}) and phase-jitter floor $1-e^{-\sigma_\phi^2}$. Guided by these limits, we introduce Joint Row--Port Mixing (\texttt{JRP-Mix}), a $107{,}361$-parameter black-box receiver without dictionaries, pattern tables, or solvers, pairing flat Di\c{t}\u{a} unitaries with signed two-index gating whose analysis-of-variance (ANOVA) interaction governs joint transport across the frozen transform-return operator $F\to R$. Across $256$ held-out layouts, \texttt{JRP-Mix} achieves $-22.89/-32.30$\,dB blind NMSE ($10/20$\,dB)---within $1.21/1.95$\,dB of numerically evaluated \texttt{WR-VB}---cutting MSE $29\%/63\%$ ($1.48/4.26$\,dB) over a $34\times$-larger CNN and beating other neural rivals by $2.33$--$13.62$\,dB with lower BER and higher receiver-realizable GMI. It retains $99.65\%$ adaptive gain, recovers complex patterns ($-7.57\to -21.99$\,dB), transfers zero-shot to unseen pairs, $20$-path, and CDL channels, and runs in $0.687$\,ms on A100 ($0.931$\,ms host P99; $65\times$--$219\times$ faster than CPU solvers).
\end{abstract}
\section{Introduction}
\label{sec:intro}
\IEEEPARstart{A}{ single} pilot packet can illuminate every receive element of a
reconfigurable array and still miss \emph{every} coefficient needed for
data transmission. In a $64$-element pattern-reconfigurable MIMO (PR-MIMO)
receiver, each element switches among $M=4$ directional radiation modes to
reshape the channel within one coherence block \cite{R19,R20}. Sequential
sounding multiplies pilot overhead by $M$, whereas single-packet
row-multiplexed sounding probes two modes---say, modes~$0$ and~$3$ ($512$
despread observations across $8$ transmit ports)---leaving data modes~$1$
and~$2$ ($1{,}024$ entries) completely unobserved (\emph{blind}). Because
all four modes sample one underlying multipath field, cross-mode recovery
is physically solvable under coherent propagation, yet it cannot reduce to
same-channel spatial interpolation.

Why do million-parameter neural receivers ($1.8$--$6.5$\,M parameters)
stall at $-16$ to $-21.4$\,dB blind normalized mean-squared error (NMSE)
and diverge under SNR or path shifts, while parametric solvers collapse
under mismatch at $45$--$150$\,ms CPU latency? We establish a wireless-AI
\emph{converse law}: whereas matched permutation symmetries boost
multi-user graph receivers
\cite{Shen2022GNNWireless,He2023AMPGNN,Wang2025TensorEquiv},
\emph{over-symmetrization} across transmit ports---via port-energy pooling
or Gram contraction---mismatches the physical uniform linear array (ULA)
steering prior and strictly elevates blind Bayes risk. Equally critical,
separable row-only or additive-gain operators cannot execute non-separable
cross-row, cross-port transport across physical sites.

Guided directly by these theoretical limits, we introduce \emph{Joint
Row--Port Mixing} (\texttt{JRP-Mix}), a unified $107{,}361$-parameter pure
black-box receiver requiring no steering dictionaries, pattern tables,
Gram/DFT front-ends, or iterative solvers. Each layer maps
packet-normalized row features through four complementary flat
Di\c{t}\u{a} complex Hadamard unitaries, applies signed two-index $\SiLU$
gating with contractive gated updates, and injects switch- and
SNR-modulated corrections into a lightweight four-mode shared readout.

\subsection{Related Work and Relation to Prior Preprints}
\emph{Reconfigurable-array CE and neural MMSE.}
Reconfigurable and fluid-antenna arrays \cite{R19,R20} infer unobserved
states via pattern covariance \cite{R14,R16}, Bayesian kernel
reconstruction (\texttt{S-BAR}) \cite{Zhang2024SBAR}, or cross-mode neural
mapping (PR-Net \cite{R01}), while neural MMSE estimators \cite{L60,ADV93}
exploit Toeplitz/circulant structure for same-channel denoising. Recent
low-overhead PR-MIMO extrapolators \cite{R02,R03} rely on a two-stage
grouping protocol whose second stage sounds all $M$ patterns before
parametric SVD/OMP extrapolation. By contrast, our single-packet protocol
leaves data modes wholly unsounded ($0$-pilot blind modes) across held-out
layouts via a pure black-box receiver (hence \cite{R02,R03} target a
different two-stage pilot regime) and proves the structural limits needed
to rival calibrated solvers.

\emph{Complex dual-axis mixing and equivariant wireless AI.}
Complex neural networks \cite{ADV44} and space--frequency mixers (CMixer
\cite{L97}) motivate native complex axis mixing; our PR-MIMO results show
why amplitude-preserving packet-RMS normalization and dynamic two-index
gating outperform per-site complex LayerNorm and static axis matrices.
Meanwhile, equivariant wireless AI
\cite{Shen2022GNNWireless,He2023AMPGNN,Wang2025TensorEquiv} exploits
matched symmetries, whereas mismatched-equivariance theory
\cite{Wang,Increase,Slippage} quantifies excess-symmetry risk. We connect
both threads via the exact transmit-port unitary chain governing PR-MIMO
blind recovery and disjoint-support two-index transport.

\emph{Relation to prior PR-MIMO preprints.}
Three conference preprints share our $64\times 8$ four-mode ten-ray
interface and joint mode/beam task: equal-moment pilot masks in \cite{L22}
($39$-DOF full sensitivity), calibrated \texttt{VarPro}/\texttt{PLA} path
refinement in \cite{L23}, and the $6.53$\,M-parameter \texttt{CGT~Net} in
\cite{L24}. This journal paper introduces the $107.4$k-parameter
\texttt{JRP-Mix} ($61\times$ smaller than \cite{L24}), generalizes
\cite{L22,L23} to $39$--$53$-DOF equivariant blind slopes and constructive
finite-SNR bounds, derives an exact random-denominator \texttt{WR-VB} and
composite phase-jitter wall, explains Gram-block port contraction, and adds
zero-shot mode-pair, complex-pattern, 3GPP CDL, link-impairment, and A100
serving studies (SNR reference $s$ follows \cite{L24}: $P_0=3.0041$,
$+4.78$\,dB above $0.9997$ in \cite{L22,L23}).

\subsection{Summary of Contributions and Notation}
\begin{enumerate}
 \item \emph{Estimator-Independent Blind-Mode Limits:} We derive an exact
 weighted-risk variational bound (\texttt{WR-VB}), prove a strict
 five-level transmit-port equivariance chain $G_1\subset\cdots\subset K$
 (Theorem~\ref{thm:chain}) with $39$--$53$-DOF high-SNR slopes
 (Theorem~\ref{thm:slope}), and establish the phase-jitter floor
 $1-e^{-\sigma_\phi^2}$ and composite bound
 (Proposition~\ref{prop:phase-floor}, Corollary~\ref{cor:comp-bound}).
 \item \emph{Flat-Unitary Two-Index Receiver and Scope Map:} We design
 \texttt{JRP-Mix} ($107.4$k params, $572.9$\,M MACs), prove
 disjoint-support ANOVA transport across the frozen transform-return
 operator $F\to R$ (Proposition~\ref{prop:anova}, $\le 7.8\times 10^{-17}$
 on checkpoints), derive the minimal $\mathcal H$ partition
 (Proposition~\ref{prop:minimal}) and partial-Jacobian law
 (Proposition~\ref{prop:jacobian}), and map scope boundaries
 (Table~\ref{tab:scope}).
 \item \emph{Near-Bound Recovery, Transfer, and Causality:} Across $256$
 held-out layouts ($10/20$\,dB), \texttt{JRP-Mix} sits within
 $1.21/1.95$\,dB of numerically evaluated \texttt{WR-VB}, cuts linear MSE
 $29\%/63\%$ ($1.48/4.26$\,dB) over $34\times$-larger Two-Map~CNN with
 lower BER and higher receiver-realizable GMI, transfers zero-shot to
 unseen pair $(2,3)$ ($-22.23$\,dB) and $20$-path channels, and verifies
 causality via five-level ladders, constructive $G_1/G_8$ bounds,
 retrained ablations, and port erasure.
 \item \emph{Complex Patterns, CDL, Link Fidelity, and Baseband Serving:}
 We verify matched complex-pattern recovery ($-7.57\to -21.99$\,dB) and
 calibration fine-tuning, static narrowband 3GPP CDL-C/D transfer, the
 phase-jitter wall, $99.65\%$ adaptive gain retention, $64$-row drift and
 coupling de-embedding, and sub-millisecond A100 serving ($0.687$\,ms
 device; $0.931$\,ms host Rx P99; $65\times$--$219\times$ faster than CPU
 solvers) alongside multi-user queuing limits.
\end{enumerate}

\emph{Notation:} Uppercase letters denote matrices/tensors; $(\cdot)^\top$,
$(\cdot)^{\mathsf H}$, $(\cdot)^*$, and $\overline{(\cdot)}$ denote
transpose, conjugate transpose, operator adjoint, and conjugation;
$\langle A,B\rangle=\operatorname{tr}(A^{\mathsf H}B)$, $\odot$, $\otimes$,
$\diag(\cdot)$, $\nrm{\cdot}_F$, and $\E[\cdot]$ denote Frobenius inner
product, Hadamard/Kronecker products, diagonal matrix, Frobenius norm, and
expectation; $\ii=\sqrt{-1}$ and $\mathcal{CN}(0,1)$ is standard complex
Gaussian. Section~\ref{sec:model} formalizes the PR-MIMO measurement model.

\section{System Model and Problem Formulation}
\label{sec:model}

\begin{figure*}[t]
 \centering
 \includegraphics[width=0.89\textwidth]{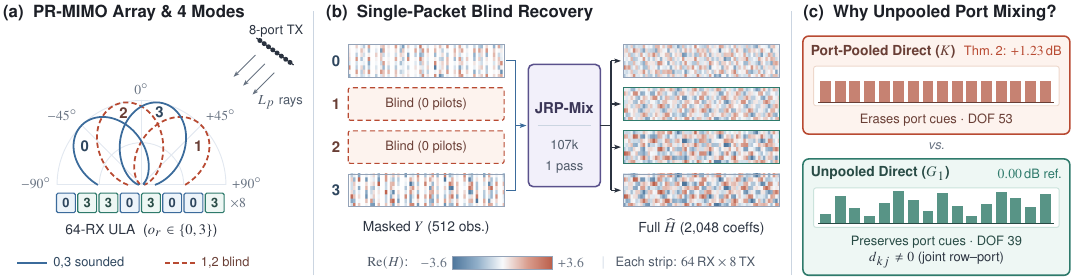}
 \caption{Single-packet blind-mode PR-MIMO recovery. (a)~$64{\times}8$ ULA with four directional modes ($\alpha=\{-45^\circ,+45^\circ,-15^\circ,+15^\circ\}$) under mixed-mode sounding $o_r\in\{0,3\}$ ($8$-element equal-moment tile $\times 8$). (b)~Pure black-box map from $512$ observations $Y$ (modes~$1,2$ blind) to all $2{,}048$ entries $\widehat H$. (c)~Port pooling ($K$, DOF~$53$, $+1.23$\,dB slope) erases steering cues, whereas unpooled $16{\times}1$ gating ($G_1$, DOF~$39$) preserves port cues and joint transport ($d_{kj}\ne 0$).}
 \label{fig:problem}
\end{figure*}

\subsection{Single-Packet Mixed-Mode Measurement Protocol}
\label{sec:model-proto}
Consider a $64$-element receive ULA where each element switches among
$M=4$ directional radiation modes, paired with an $8$-port transmit ULA
(Fig.~\ref{fig:problem}(a)). Let $H_m\in\C^{64\times 8}$ denote the
homogeneous channel when all receive elements use mode $m\in\{0,1,2,3\}$.
Under per-row switch vector $o\in\{0,1,2,3\}^{64}$, row $r$ observes mode
$o_r$, forming $H(o)_{r,:}=(H_{o_r})_{r,:}$. With an orthogonal pilot
matrix $P\in\C^{8\times T_p}$ ($PP^{\mathsf H}=E_p I_8$, $T_p\ge 8$),
despreading yields the $512$-entry observation
\begin{align}
 Y &= H(o)+\sqrt{\nu}\,Z,\label{eq:probe}\\
 \widehat H &= f_\Theta(Y,o,s)\in\C^{4\times 64\times 8},
 \label{eq:contract}
\end{align}
where $Z$ has i.i.d.\ $\mathcal{CN}(0,1)$ entries independent of $H$ and
$\nu=N_0/E_p=P_0 10^{-s/10}$ ($P_0=3.00410352$) at reference SNR $s$\,dB.
The pure black-box receiver $f_\Theta$ observes only $(Y,o,s)$---never
clean power, path count, angles, pattern tables, or a second pilot---and
reconstructs all $2{,}048$ four-mode entries in one pass
(Fig.~\ref{fig:problem}(b)). Full four-mode recovery is needed because the
data-phase mode layout is chosen \emph{after} sounding (via adaptive
mode/beam switching in Section~\ref{sec:model-link} or dynamic scheduling),
so the eventual data layout cannot be probed directly, while four
sequential probes at equal pilot energy $8E_p$ incur $4\times$ higher
per-probe noise. Applying $\widehat H$ to data layout
$a\in\{0,1,2,3\}^{64}$ selects row $r$ from $\widehat H_{a_r}$.

\subsection{Nominal Ten-Ray Channel and Packet-Normalized Blind Risk}
\label{sec:model-channel}
In the nominal narrowband simulator, half-wavelength ULAs with zero-based
indices $r\in\{0,\dots,63\}$ and $p\in\{0,\dots,7\}$ observe $L_p$
far-field paths ($L_p=10$ nominally):
\begin{equation}
 (H_m)_{rp}=\sum_{\ell=1}^{L_p}c_\ell\,g_m(\theta_\ell)\,
       e^{\ii\pi(r\sin\theta_\ell-p\sin\phi_\ell)},
 \label{eq:field}
\end{equation}
with mutually independent $\theta_\ell\sim\mathcal{U}[-60^\circ,60^\circ]$,
$\phi_\ell\sim\mathcal{U}[-90^\circ,90^\circ]$, and isotropic unit-sphere
gains $c\in\C^{L_p}$ ($\nrm{c}_2=1$). Using the rotated 3GPP~TR~38.901
horizontal cut with boresights $\alpha=(-45^\circ,45^\circ,-15^\circ,15^\circ)$
and wrapped offset $\Delta_m=\theta-\alpha_m\in[-180^\circ,180^\circ)$,
\begin{equation}
 g_m(\theta)=10^{[8-\min\{12(\Delta_m/65^\circ)^2,30\}]/20}.
 \label{eq:gains}
\end{equation}
Nominal per-entry mean power is $2.57354$ (modes~$0,1$) and $3.44324$
(modes~$2,3$), averaging $3.00839\approx P_0$ ($+4.78$\,dB above $0.9997$
in \cite{L22,L23}); over wide azimuth $[-170^\circ,170^\circ]$ it is
$1.28844$ ($-3.68$\,dB below $P_0$). Equations~\eqref{eq:field}--\eqref{eq:gains}
generate simulation labels only and never enter \texttt{JRP-Mix}.

Partition the $2{,}048$ entries into sounded entries $\obs$ ($512$),
completely unsounded \emph{blind-mode} entries $\blind$ ($1{,}024$ under
two-mode sounding), unsounded gaps of sounded modes $\holes$ ($512$ for
two-mode; $1{,}536$ for four-mode), and full field $\fullfield$. For any
nonempty $\mathcal A$, the packet-normalized error and risk are
\begin{align}
 r_{\mathcal A}&=\frac{\nrm{\widehat H_{\mathcal A}-H_{\mathcal A}}_F^2}
                      {\nrm{H_{\mathcal A}}_F^2},\nonumber\\
 R_{\mathcal A}(f)&=\E[r_{\mathcal A}],\qquad
 \NMSE_{\mathcal A}=10\log_{10}R_{\mathcal A}.
 \label{eq:nmse}
\end{align}
Minimizing $R_{\blind}(f)$ yields the inverse-energy-weighted Bayes rule
$f^\star(y)=\E[H_{\blind}/\mathcal{E}_{\blind}\mid Y=y]/\E[1/\mathcal{E}_{\blind}\mid Y=y]$
with random blind energy $\mathcal{E}_{\blind}:=\nrm{H_{\blind}}_F^2$.
For layout-averaged census evaluation on $(0,3)$, we enumerate all
$2^8=256$ concatenations of the eight-element Prouhet tile $03303003$ and
its complement \cite{L22}, all matching moments $\sum_{r:o_r=m}r^j$
($j=0,1,2$) and held strictly out of training.

\subsection{Downstream Link Detection, Adaptive Switching, Drift, and Coupling}
\label{sec:model-link}
In the fixed-layout link, $8$ unit-power QPSK streams ($256$ channel uses
per scene) traverse blind alternating layout $\{1,2\}$ at data noise
$\nu_d=P_0/10$ under plug-in LMMSE detection and receiver-realizable $s=1$
generalized mutual information (GMI; Supplement Sec.~XII-A), serving as a
standardized worst-case open-loop stress test of the unsounded field. In
the single-stream adaptive switch/beam task \cite{lsAfsheen,lsHe}, action
$a=16j+k$ picks one of $16$ balanced blind layouts and $16$ oversampled
transmit DFT beams
$f_{kp}=e^{\ii 2\pi kp/16}/\sqrt{8}$. Letting $u_a=H^{\mathrm{data}}_j f_k$,
$p_a:=\nrm{u_a}_2^2$, and $\widehat u_a=\widehat H^{\mathrm{data}}_j f_k$,
the receiver chooses $\widehat a=\arg\max_a\nrm{\widehat u_a}_2^2$ and
applies the \emph{stale matched-filter combiner}
$\widehat w=\widehat u_{\widehat a}/\nrm{\widehat u_{\widehat a}}_2$,
realizing effective SNR gain
\begin{equation}
 g(\widehat a,\widehat w)
 =\frac{|\widehat u_{\widehat a}^{\mathsf H}u_{\widehat a}|^2}
       {\nrm{\widehat u_{\widehat a}}_2^2}
 =|\widehat w^{\mathsf H}u_{\widehat a}|^2
 \;\le\; p_\star:=\max_a p_a,
 \label{eq:adaptive-gain}
\end{equation}
with adaptive gain retention $\E[g/p_\star]$.

Under i.i.d.\ per-row phase drift $\Phi=\diag(e^{\ii\varphi_r})$
($\varphi_r\sim\mathcal N(0,\sigma_\varphi^2)$), $p_a$ is invariant while
stale combining obeys the exact $64$-row law
$\E_\Phi[|\widehat w^{\mathsf H}\Phi u_{\widehat a}|^2]
=e^{-\sigma_\varphi^2}g_0(\widehat a,\widehat w)
+(1-e^{-\sigma_\varphi^2})\sum_{r=0}^{63}|\widehat w_r|^2|u_{\widehat a,r}|^2$
with $g_0:=|\widehat w^{\mathsf H}u_{\widehat a}|^2$ (predicting $76.40\%$
for flat row magnitudes at $30^\circ$, or $76.13\%$ scaled by nominal
$99.65\%$). With $(\mathcal P_o H)_{r,:}=(H_{o_r})_{r,:}$, tridiagonal
coupling $C=I_{64}+\kappa e^{\ii\pi/5}A_{\mathrm{line}}$ acts \emph{after}
switching so $Y=C\mathcal P_o H+\sqrt{\nu}Z$, $F_m=CH_m$, and
$H^{\mathrm{data}}_d=\Phi C\mathcal P_d H$; direct assembly forms
$\mathcal P_d\widehat F$ while linear de-embedding forms
$C\mathcal P_d(C^{-1}\widehat F)$ (Supplement Sec.~XII-C). Section~\ref{sec:limits}
derives the fundamental estimation limits.

\section{Fundamental Estimation Limits: Variational Risk, Port Symmetry, and Calibration Floors}
\label{sec:limits}
We establish three estimator-independent limits for single-packet
blind-mode recovery under \eqref{eq:probe}--\eqref{eq:nmse}: an exact
variational risk bound, strict port-equivariance risk ordering and
high-SNR slopes, and an unrecoverable inter-mode phase-calibration wall.

\subsection{Exact Weighted-Risk Variational Lower Bound (WR-VB)}
\label{sec:limits-wrvb}
Because $\mathcal{E}_{\blind}=\nrm{H_{\blind}}_F^2$ is random and coupled
with $H_{\blind}$, standard unweighted Bayesian Cram\'er--Rao bounds do
not lower-bound $R_{\blind}(f)$ in \eqref{eq:nmse}. Extending weighted
van~Trees and manifold score identities \cite{bGill,bJupp,bTsang,bAharon},
let $e=\widehat H_{\blind}-H_{\blind}$ and let $\{Z_i\}_{i=0}^2$ be
real-linearly combined target-space test fields satisfying integration by
parts against the exact continuous ten-ray prior \eqref{eq:field}--\eqref{eq:gains}.
Because integration by parts enforces score orthogonality
$\E[\operatorname{Re}\langle \widehat H_{\blind}(Y),Z_i\rangle]=0$, the
inner product
$m_i=\E[\operatorname{Re}\langle e,Z_i\rangle]=-\E[\operatorname{Re}\langle H_{\blind},Z_i\rangle]$
is strictly independent of any receiver $f$. With
$Q_{ij}=\E[\mathcal{E}_{\blind}\operatorname{Re}\langle Z_i,Z_j\rangle]$,
completing the square on
$e/\sqrt{\mathcal{E}_{\blind}}-\sqrt{\mathcal{E}_{\blind}}\sum_i a_i Z_i$
yields
\begin{equation}
 R_{\blind}(f)\;\ge\; 2 a^\top m - a^\top Q a
 \label{eq:wrvb}
\end{equation}
for \emph{every} measurable receiver $f$ and every independently fixed
$a\in\R^3$, without ever replacing $\mathcal{E}_{\blind}$ by
$\E[\mathcal{E}_{\blind}]$. Supplement Sec.~X proves admissibility
($\E[\mathcal{E}_{\blind}^{-2}]<\infty$ via Vandermonde minors), derives
conditional \texttt{WR-VB~(Phase)} and \texttt{WR-VB~(Sphere)}, and
combines $Z_0$ with boundary-tapered angular score fields $Z_\theta,Z_\phi$
for unconditional \texttt{WR-VB~(Joint)}. Auxiliary weights $a$ are fitted
strictly on independent scenes, and averaging across layouts preserves
\eqref{eq:wrvb}. Writing $B:=2a^\top m-a^\top Q a$, the logarithmic gap
decomposes exactly as
$10\log_{10}(R_{\blind}(f)/B)=10\log_{10}(R_{\blind}(f)/R_{\mathrm{Bayes}})
+10\log_{10}(R_{\mathrm{Bayes}}/B)$, summing receiver suboptimality and
variational bound looseness.

\subsection{Transmit-Port Equivariance Ordering and High-SNR Blind Slopes}
\label{sec:limits-sym}
Imposing excess transmit-port symmetry---such as pooling feature energies
across port blocks or contracting ports into a Gram matrix---conflicts
with transmit ULA steering geometry. Let unitary $\Omega\in\C^{8\times 8}$
act via $\Omega\cdot Y:=Y\Omega^\top$; an estimator $f$ is $G$-equivariant
if $f(\Omega\cdot Y)=\Omega\cdot f(Y)$ for all $\Omega\in G$. For
$m\in\{1,2,4,8\}$, define
$P_m=\{\diag(e^{\ii\alpha_{p\bmod m}}):\alpha\in\R^m\}$,
$D_m=\diag((-1)^{\lfloor p/m\rfloor})$, and $G_m=\langle P_m,D_m\rangle$,
and let $K\subset U(8)$ apply independent $2\times 2$ unitaries on the
four mirror port pairs $\{p,7-p\}$. With port reversal $J$ ($p\mapsto 7-p$),
the nominal departure prior $\phi_\ell\sim\mathcal U[-90^\circ,90^\circ]$
is $J$-invariant, so $\mathcal H:=\langle G_1,J\rangle$ incurs no extra
Bayes penalty over $G_1$.

\begin{theorem}[Strict Finite-SNR Port-Equivariance Risk Chain]\label{thm:chain}
Let $R(G):=\inf_{f\text{ }G\text{-equiv.}} R_{\blind}(f)$ over all
measurable $G$-equivariant estimators. For any fixed two-mode layout $o$
and $0<\nu<\infty$ under \eqref{eq:field}--\eqref{eq:gains},
\begin{equation}
 R_{\rm Bayes}<R(G_1)<R(G_2)<R(G_4)<R(G_8)<R(K),
 \label{eq:riskchain}
\end{equation}
where $R_{\rm Bayes}$ is the unconstrained Bayes risk and $R(\mathcal H)=R(G_1)$.
\end{theorem}
\begin{IEEEproof}[Proof outline]
Haar randomization over any compact $G\subset U(8)$ yields the
$G$-equivariant inverse-blind-energy-weighted posterior mean $f_G^\star$,
whose excess risk over $G'\subset G$ equals the expected weighted squared
distance between $f_{G'}^\star$ and $f_G^\star$ \cite{Wang}. Because
uniform $\phi_\ell$ concentrates spatial frequency near endfire, $D_1\in G_1$
already breaks prior invariance ($R_{\rm Bayes}<R(G_1)$); Supplement
Secs.~II and~VII construct explicit row probes separating successive
orbits along $G_1\subset G_2\subset G_4\subset G_8\subset K$.
\end{IEEEproof}
Specifically, an even-port probe satisfies $D_1 v=v$ and forces zero
odd-port predictions under $G_1$, whereas the endfire-peaked arcsine
density of $\sin\phi_\ell$ drives the unconstrained odd-port posterior
nonzero; under uniform $\sin\phi_\ell\sim\mathcal U[-1,1]$, $D_1$ instead
preserves prior invariance ($R_{\rm Bayes}=R(G_1)$ at all SNRs), proving
that the first strict gap stems directly from the uniform-angle prior.

Let $f_{G,\nu}^\star$ attain the unconditional $G$-equivariant Bayes risk
$R(G)$ at noise variance $\nu$, and define its scene-conditional risk
$R(G\mid\text{scene}):=\E_Z[\nrm{f_{G,\nu}^\star(H(o)+\sqrt{\nu}Z)-H_{\blind}}_F^2\mid\text{scene}]/\nrm{H_{\blind}}_F^2$.
Stacking real and imaginary parts directly (so each real noise coordinate
of $\sqrt{\nu}Z$ has variance $\nu/2$), let $J_{\obs}$ and $J_{\blind}$
denote the real Jacobians of noiseless $H(o)$ and $H_{\blind}$ in local
coordinates on the $G$-randomized support.

\begin{theorem}[High-SNR Ten-Ray Blind-Mode Linear-Risk Slopes]\label{thm:slope}
On alternating~$03$, the $256$-layout equal-moment census, and
Two-Block~$03$, for a generic nominal ten-ray scene as $\nu\to 0$, the
first-order linear-risk slope $s_G:=\lim_{\nu\to 0} R(G\mid\text{scene})/\nu$
(distinct from log-asymptotic order) satisfies
\begin{equation}
 s_G
 =\lim_{\nu\to 0}\frac{R(G\mid\text{scene})}{\nu}
 =\frac{\operatorname{tr}\!\big(J_{\blind}(J_{\obs}^\top J_{\obs})^{-1}J_{\blind}^\top\big)}
       {2\nrm{H_{\blind}}_F^2},
 \label{eq:slope}
\end{equation}
with exact local support dimensions $39$ ($R_{\rm Bayes},G_1$), $40$
($G_2$), $42$ ($G_4$), $45$ ($G_8$), and $53$ ($K$).
\end{theorem}
Across $32{,}768$ Monte Carlo scenes on Alt.~03, median slope penalties
$10\log_{10}(s_G/s_{\rm Bayes})$ are $0$, $+0.098$, $+0.290$, $+0.562$,
and $+1.226$\,dB. Theorem~\ref{thm:slope} generalizes \cite[Sec.~III]{L22}
and \cite[eq.~(4)]{L23} to equivariant blind slopes (Supplement Sec.~V;
exact ranks $39,40,42,45,53$ verified on $4{,}096/4{,}096$ QR scenes in
Supplement Sec.~XV-A): coarser port symmetry adds nuisance dimensions that
blur departure resolution (Fig.~\ref{fig:problem}(c)).

\subsection{Inter-Mode Phase-Calibration Wall and Composite Bound}
\label{sec:limits-cal}
To separate architectural symmetry losses from physical unobservability,
consider uncalibrated RF phase jitter on unsounded modes.

\begin{proposition}[Universal Blind-Mode Phase-Jitter Floor]\label{prop:phase-floor}
Suppose blind modes $m\in\blind$ incur independent per-packet zero-mean
Gaussian phase errors $\delta_m\sim\mathcal N(0,\sigma_\phi^2)$ (or
independent per-row errors $\delta_{mr}\sim\mathcal N(0,\sigma_\phi^2)$,
where $\sigma_\phi$ denotes phase-jitter standard deviation, distinct from
departure azimuth $\phi_\ell$) independent of $(Y,H)$, producing
$\tilde H_m=e^{\ii\delta_m}H_m$. Then
\emph{every} measurable receiver $f(Y,o,s)$---even an oracle knowing
exact $H_{\blind}$---satisfies
\begin{equation}
 R_{\blind}(f)\;\ge\; 1-e^{-\sigma_\phi^2},
 \label{eq:calfloor}
\end{equation}
uniquely attained by $e^{-\sigma_\phi^2/2}H_{\blind}$ ($-21.20$\,dB at
$\sigma_\phi=5^\circ$; $-15.23$\,dB at $10^\circ$).
\end{proposition}
\begin{IEEEproof}
Since $|\tilde H_m|=|H_m|$, $\mathcal{E}_{\blind}=\nrm{H_{\blind}}_F^2$ is
$\delta$-invariant. Taking $\E_\delta$ given $(Y,H)$ yields
$(\nrm{\widehat H_{\blind}-\sqrt{\rho}\,H_{\blind}}_F^2+(1-\rho)\mathcal{E}_{\blind})/\mathcal{E}_{\blind}$
with $\rho:=e^{-\sigma_\phi^2}$, uniquely minimized at
$\sqrt{\rho}\,H_{\blind}$ with value $1-\rho$.
\end{IEEEproof}

\begin{corollary}[Composite Noise--Jitter Lower Bound]\label{cor:comp-bound}
Under Proposition~\ref{prop:phase-floor} with $\rho:=e^{-\sigma_\phi^2}$,
every measurable receiver $f(Y,o,s)$ obeys
\begin{equation}
 R_{\blind}^{\mathrm{jit}}(f)
 =(1-\rho)+\rho\,R_{\blind}(\rho^{-1/2}f)
 \;\ge\; (1-\rho)+\rho\,R_{\mathrm{WR\text{-}VB}},
 \label{eq:compfloor}
\end{equation}
tightening the $5^\circ$ wall from $-21.20$\,dB (oracle) to $-19.42$\,dB
at $10$\,dB SNR and $-20.99$\,dB at $20$\,dB SNR.
\end{corollary}

Section~\ref{sec:limits} dictates three structural imperatives for a
compact black-box receiver: preserve full per-port distinguishability
($G_1/\mathcal H$), maintain global amplitude contrast with non-separable
cross-row, cross-port transport, and approach \texttt{WR-VB} without
parametric priors. Section~\ref{sec:net} realizes all three in
\texttt{JRP-Mix}.

\section{The JRP-Mix Black-Box Receiver Architecture}
\label{sec:net}
\begin{figure*}[t]
 \centering
 \includegraphics[width=0.88\textwidth]{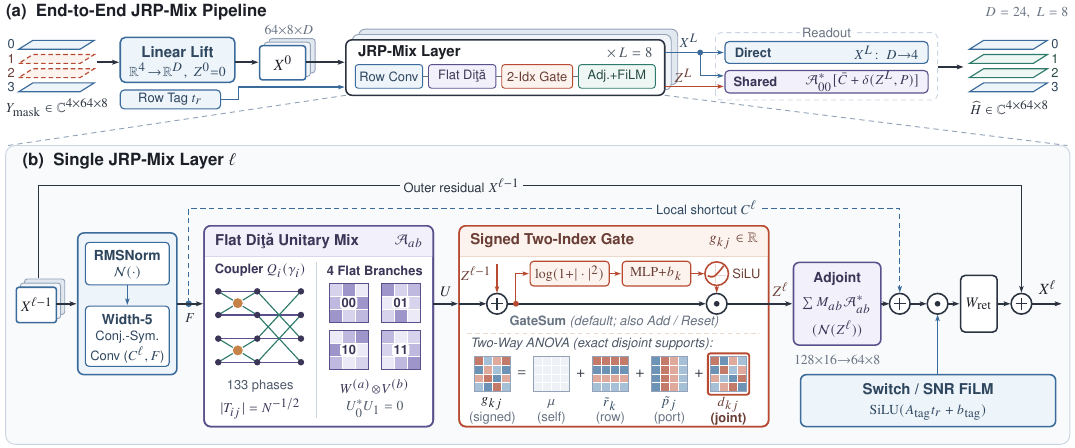}
 \caption{Unified $107.4$k-parameter pure black-box \texttt{JRP-Mix} receiver ($D{=}24$, $L{=}8$). (a)~Pipeline mapping mode-masked $Y_{\mathrm{mask}}\in\C^{4\times 64\times 8}$ ($512$ obs.; blind modes dashed) via bias-free lifting, $L{=}8$ mixing layers, and \texttt{Direct} ($X^L$) or canonical \texttt{Shared} ($X^L,Z^L$) readout to $\widehat H$. (b)~Layer $\ell$: packet-RMSNorm $\mathcal N(\cdot)$, width-$5$ conjugate-symmetric row conv ($F{=}X^0$ at $\ell{=}1$, $C^\ell$ for $\ell{>}1$), four flat Di\c{t}\u{a} branches $\mathcal A_{ab}$ ($133$ phases, $U_0^*U_1=0$), signed two-index gate $g_{kj}\in\R$ (\texttt{GateSum}; \texttt{Add}/\texttt{Reset} controls) with ANOVA $g_{kj}=\mu+\tilde r_k+\tilde p_j+d_{kj}$ (Proposition~\ref{prop:anova}), adjoint return, and switch/SNR FiLM.}
 \label{fig:receiver}
\end{figure*}

Because unsounded modes lack measured entries for spatial interpolation,
\texttt{JRP-Mix} alternates between physical antenna rows
$X^\ell\in\C^{64\times 8\times D}$ preserving per-row switch states and a
learned transform grid $Z^\ell\in\C^{128\times 16\times D}$ of
$K_r\times K_t=128\times 16$ complex \emph{addresses} $(k,j)$ jointly
mixing rows and ports (Fig.~\ref{fig:receiver}). Throughout,
\texttt{JRP-Mix} denotes our unified canonical receiver ($D=24$, $L=8$,
$107{,}361$ parameters, $572.9$\,M MACs/packet) pairing contractive
\texttt{GateSum} updates with a lightweight \texttt{Shared} four-mode
readout; linear \texttt{Direct} readout ($104{,}593$ parameters) serves as
our analytical base class, while \texttt{Add} and memoryless \texttt{Reset}
are evaluated as recurrence ablations in Section~\ref{sec:mech}.

\subsection{Input Lifting, Packet-RMS Normalization, and Flat Di\c{t}\u{a} Mixing}
\label{sec:net-mix}
Unless noted as complex, trainable channel maps share real weights across
quadratures, guaranteeing exact global phase equivariance
$f_\Theta(e^{\ii\varphi}Y,o,s)=e^{\ii\varphi}f_\Theta(Y,o,s)$. We lift the
mode-masked observation tensor $Y_{\mathrm{mask}}\in\C^{4\times 64\times 8}$
with entries $(Y_{\mathrm{mask}})_{mrp}=Y_{rp}\mathbf 1\{o_r=m\}$ via a
bias-free real map $\R^4\to\R^D$ to $X^0\in\C^{64\times 8\times D}$, form row tag
$t_r=e_{o_r}+\mathrm{MLP}(s/20)\in\R^D$, and initialize $Z^0=0$. Because
cross-mode recovery depends on relative radiation-pattern gain contrasts
across rows, per-site $2\times 2$ complex LayerNorm destroys critical
amplitude cues (global packet-RMS with FiLM recovers $+2.46$\,dB in
Adapted CMixer, Section~\ref{sec:primary}); \texttt{JRP-Mix} instead applies
amplitude-preserving \emph{packet-RMS normalization} $\mathcal N(U)$
(dividing by global per-packet quadrature rms, floor $10^{-5}$ inside the
square root).

Let $W=[W_0^\top,W_1^\top]^\top\in\C^{128\times 64}$ stack two learned
$64$-point unitaries and $V=[V_0^\top,(V_0 J)^\top]^\top\in\C^{16\times 8}$
stack an $8$-point unitary and its column reversal $J$. Each unitary grows
recursively from $[1]$ via the transposed right-Di\c{t}\u{a} complex
Hadamard factorization \cite{Dita,ADV200}:
\begin{equation}
 T'_{2i+a,2p+b}=T_{ip}[Q_i]_{ab},\quad
 Q_i=\frac{1}{\sqrt{2}}
 \begin{bmatrix}e^{\ii\gamma_i}&e^{-\ii\gamma_i}\\
 \ii e^{\ii\gamma_i}&-\ii e^{-\ii\gamma_i}\end{bmatrix},
 \label{eq:bank}
\end{equation}
with $a,b\in\{0,1\}$ and balanced two-phase couplers \cite[eq.~(15)]{GuOpt}
(verified to $\le 1.2\times 10^{-14}$ FP64 unitarity across all trained
checkpoints; Supplement Secs.~II-A and~XV-A).
With $2(64-1)+(8-1)=133$ randomly initialized phases, induction guarantees
orthonormal rows, equal magnitudes $|T_{ij}|=N^{-1/2}$ (\emph{flatness}),
and reversal symmetry without dictionaries or fixed DFTs. To furnish a
second orthogonal reading per axis, define complementary banks
\begin{align}
 W^{(0)}&=W,&W^{(1)}&=\ii S_{64} W D_a,\nonumber\\
 V^{(0)}&=V,&V^{(1)}&=\ii S_{8} V D_b,
 \label{eq:complement}
\end{align}
with $S_n=\diag(I_n,-I_n)$ and monotone, odd-symmetric, rms-normalized
real diagonals $D_a,D_b$. Let $(U_0,U_1,D_{\rm coord})$ denote either
$(W^{(0)},\allowbreak W^{(1)},\allowbreak D_a)$ or
$(V^{(0)},\allowbreak V^{(1)},\allowbreak D_b)$; opposite halves cancel
$U_0^*U_1=0$, giving the exact frame identity
\begin{equation}
 [U_0\ U_1]^*[U_0\ U_1]=2\diag(I,D_{\rm coord}^2).
 \label{eq:complementproof}
\end{equation}

At layer $\ell\in\{1,\dots,8\}$ (Fig.~\ref{fig:receiver}(b)), a width-$5$
conjugate-symmetric complex row convolution maps $\mathcal N(X^{\ell-1})$
to $C^\ell$. Setting $F=X^0$ ($\ell=1$) or $F=C^\ell$ ($\ell>1$) and
$\mathcal A_{ab}(F)=W^{(a)}F(V^{(b)})^\top$ ($a,b\in\{0,1\}$), each layer
executes
\begin{align}
 U&=\sum_{a,b}\mathcal A_{ab}(L_{ab}F),\qquad
 E=\log(1+|Z^{\ell-1}+U|^2),\nonumber\\
 Z^\ell&=(Z^{\ell-1}+U)\odot\SiLU(b_k+g_{\rm MLP}(E)),
 \label{eq:forward}\\
 R&=\sum_{a,b}M_{ab}\mathcal A_{ab}^*(\mathcal N(Z^\ell)),\nonumber\\
 X^\ell&=X^{\ell-1}+W_{\rm ret}\big[(C^\ell+R)\odot\SiLU(A_{\rm tag}t_r+b_{\rm tag})\big],
 \label{eq:return}
\end{align}
where $L_{ab},M_{ab},W_{\rm ret}\in\R^{D\times D}$ are real projections,
$g_{\rm MLP}$ is a two-layer $\SiLU$ MLP applied per address $(k,j)$,
$b_k\in\R^D$ is a row-address bias, and $(A_{\rm tag},b_{\rm tag})$ form
the row FiLM gate. In Section~\ref{sec:mech}'s recurrence controls,
\texttt{Add} sets $Z^\ell=Z^{\ell-1}+U\odot\SiLU(b_k+g_{\rm MLP}(E))$ and
memoryless \texttt{Reset} sets
$Z^\ell=U\odot\SiLU(b_k+g_{\rm MLP}(\log(1+|U|^2)))$ at identical cost.
Because real $g_{kj}=\SiLU(b_k+g_{\rm MLP}(E_{kj}))$ is unconstrained in
sign, it preserves phase equivariance while enabling $\pi$ phase flips for
active sidelobe cancellation.

\subsection{Signed Two-Index Gating and Disjoint-Support ANOVA}
\label{sec:net-anova}
Fix one layer and channel, and let $g_{kj}\in\R$ be the realized gate on a
flat unitary pair $(W_h,V_h)$ ($64\times 64$ and $8\times 8$). Unique
two-way ANOVA decomposes $g$ into grand mean, row-only, port-only, and
doubly centered interaction terms:
\begin{equation}
 g_{kj}=\mu+\tilde r_k+\tilde p_j+d_{kj},
 \label{eq:anova}
\end{equation}
where $\mu=\overline g_{\cdot\cdot}$, $\tilde r_k=\overline g_{k\cdot}-\mu$,
$\tilde p_j=\overline g_{\cdot j}-\mu$, and $\sum_k d_{kj}=\sum_j d_{kj}=0$.
On the frozen transform-return operator $F\to R$, whose per-quadrant linear
core is
$L_g=(W_h^*\otimes V_h^*)\diag(\operatorname{vec} g)(W_h\otimes V_h)$,
flatness locks each ANOVA component to a distinct physical transfer axis:

\begin{proposition}[Disjoint-Support Two-Index ANOVA Transport]\label{prop:anova}
On the frozen transform-return operator $F\to R$ of a flat product
transform $(W_h,V_h)$, the four terms in \eqref{eq:anova} map to four
pairwise disjoint supports of the $512\times 512$ physical matrix $L_g$:
$\mu$ acts only on $(r',p')=(r,p)$; $\tilde r_k$ only on
$r'\ne r,p'=p$; $\tilde p_j$ only on $r'=r,p'\ne p$; and $d_{kj}$
exclusively on joint transfers $r'\ne r,p'\ne p$, with
$\nrm{L_g}_F^2=\nrm{g}_F^2=512\mu^2+8\nrm{\tilde r}_2^2+64\nrm{\tilde p}_2^2
+\nrm{d}_F^2$ (the squared Frobenius norms of the orthogonal $64\times 8$
broadcast terms $\mu\mathbf{1}\mathbf{1}^\top$, $\tilde r\mathbf{1}^\top$,
$\mathbf{1}\tilde p^\top$, and $d$). Setting $d_{kj}=0$ (additive gating
\cite{Tera}) zeros the entire joint row--port block of $F\to R$ identically
while leaving all other entries untouched.
\end{proposition}
\begin{IEEEproof}
For any flat unitary $W_h$ and zero-mean vector $a$, the conjugated matrix
$W_h^*\diag(a)W_h$ has zero diagonal while constant vectors yield multiples
of $I$. Expanding $d_{kj}$ into outer products of zero-mean vectors
isolates $r'\ne r,p'\ne p$, and unitary invariance gives the norm identity
per flat pair $(W_h,V_h)$. On complementary branches \eqref{eq:complement},
diagonal $D_a,D_b$ scale entries pointwise without enlarging support, so
all four disjoint supports---and exact zeroing of the joint block of
$F\to R$ when $d_{kj}=0$---hold across all branches and feature sums, while
the unweighted norm identity holds per flat pair $(W_h,V_h)$.
\end{IEEEproof}
Auditing all $10$ trained \texttt{JRP-Mix} checkpoints confirms
\eqref{eq:bank}--\eqref{eq:anova} to machine precision (FP64 unitarity
$\le 1.2\times 10^{-14}$, flatness $\le 1.7\times 10^{-16}$, FP32 frame
off-diagonal $\le 5.7\times 10^{-7}$, ANOVA leakage
$\le 7.8\times 10^{-17}$; converse uniqueness via \cite{ChanHamming} and
witness rank in Supplement Secs.~IV-E--F, XV-A).

\subsection{Port-Symmetry Realization, Recurrence Contraction, and Shared Readout}
\label{sec:net-sym-readout}
Let $T=D_1$ and call a pre-gate port partition \emph{$T,J$-respecting} if
the permutations induced by $T$ and $J$ map groups onto groups.

\begin{proposition}[Port-Symmetry Realization and Minimal Partition]\label{prop:minimal}
In \texttt{JRP-Mix (Direct)} (under \texttt{GateSum}, \texttt{Add}, or
\texttt{Reset}), averaging $|Z^{\ell-1}+U|^2$ (or $|U|^2$ under
\texttt{Reset}) across consecutive size-$m$ port blocks
($m\in\{1,2,4,8\}$) before $\log(1+\cdot)$ and broadcasting enforces exact
common port group $G_m\cup G_m J$ (whose Bayes risk equals $R(G_m)$ by
$J$-invariance of $\phi_\ell$); full $16$-port pooling enforces
$K$-equivariance. Among fixed $T,J$-respecting partitions, the minimum
group count keeping common port-unitary symmetry equal to
$\mathcal H=\langle G_1,J\rangle$ is four (parity $\times$ half), whereas
two groups per layer suffice across two layers (parity in one; half or
parity-XOR-half in another).
\end{proposition}
\begin{IEEEproof}[Proof outline]
At the final doubling \eqref{eq:bank}, the conjugated reflection
$Q_i\diag(1,-1)Q_i^*$ swaps paired addresses up to phases, forcing $G_1$
even unpooled; the last $\log_2 m$
doublings mix strictly within size-$m$ blocks, so $P_m$ acts within blocks
and $D_m$ permutes blocks ($D_8=I$). Under full pooling, mirror symmetry
of $D_b^2$ and \eqref{eq:complementproof} make $K$ unitary and intertwined
with \eqref{eq:return} (valid for all recursions since $Z^0=0$). For
minimality, parity and half swaps generate a four-element group that
cannot act faithfully on $<4$ labels, forcing an excess continuous
symmetry; conversely, an explicit quartic response confines common
symmetries to $\mathcal H$ (Supplement Secs.~II--III).
\end{IEEEproof}

Because $Z^\ell$ recurses across eight layers, avoiding expansive carry-over
of stale address states is equally critical to multi-layer stability and
high-SNR precision.

\begin{proposition}[Partial-Jacobian Memory Sensitivity]\label{prop:jacobian}
Fix address $(k,j)$ and hold incoming $u\in\C^D$ fixed pre-normalization.
Let $g(e)=\SiLU(b_k+g_{\rm MLP}(\log(1+e)))$ have Jacobian
$J_g=\partial g/\partial e$, factor $q=u+z=p\odot r$ ($r=|q|,|p_i|=1$),
write $a+\ii b=\overline p\odot u$, and set $\mathsf D_x=\diag(x)$. The
real partial Jacobians of $Z^\ell$ with respect to $z=Z^{\ell-1}$ satisfy
\begin{align}
 \nrm{J_{\rm A}}_2^2&\ge 1+4\nrm{\mathsf D_b J_g \mathsf D_r}_2^2,
 \label{eq:jac_add}\\
 \nrm{J_{\rm R}}_2&=\max\!\big\{\nrm{\mathsf D_g+2\mathsf D_r J_g
  \mathsf D_r}_2,\ \nrm{g}_\infty\big\}
 \label{eq:jac_rep}
\end{align}
for \texttt{Add} and canonical \texttt{GateSum}, respectively.
\end{proposition}
Hence \texttt{Add} always expands whenever $\mathsf D_b J_g\mathsf D_r\ne 0$,
whereas \texttt{GateSum} permits local contraction ($\nrm{J_{\rm R}}_2<1$)
while retaining negative gains ($g<0$).

For four-mode output without pattern tables, \texttt{Direct} maps $X^L$
linearly ($D\to 4$, $104{,}593$ parameters). Canonical \texttt{JRP-Mix}
adds a lightweight \texttt{Shared} readout head ($107{,}361$ parameters
total): from provisional mode predictions $P=\{P_m\}_{m=0}^3$ of $X^L$, it
forms $C_m=\mathcal A_{00}(P_m)$, predicts a complex address correction
$\delta(Z^L,P)\in\C^{128\times 16}$ from $Z^L$ and four transformed views
of $P$ (Supplement Sec.~I-B), and synthesizes
\begin{equation}
 \widehat H_m=\tfrac14\mathcal A_{00}^*
  \left[b_{km}^{\rm out}\left(\tfrac14\sum_{a=0}^3 C_a+\delta(Z^L,P)\right)\right]
 \label{eq:head}
\end{equation}
using learned real mode-row weights $b^{\rm out}\in\R^{128\times 4}$.

\subsection{Arithmetic Complexity and Applicability Scope Roadmap}
\label{sec:net-scope}
Canonical \texttt{JRP-Mix} uses $107{,}361$ parameters and $572.9$\,M
MACs/packet ($562.0$\,M \texttt{Direct}; Supplement Table~IV)---$16\times$--$61\times$
fewer parameters than CMixer-RMS ($1.76$\,M, $1{,}681$\,M MACs),
Two-Map~CNN ($3.69$\,M, $486.0$\,M MACs), and \texttt{CGT~Net} ($6.53$\,M,
$2{,}457$\,M MACs; full comparator specifications in Supplement Table~III).

\begin{remark}[Bayes Limits vs.\ Finite-Capacity Network Scope]\label{rem:scope}
Table~\ref{tab:scope} maps each theorem's exact validity:
Theorems~\ref{thm:chain}--\ref{thm:slope} bound \emph{Bayes-optimal}
equivariant risk ($+0.10$--$+1.23$\,dB slopes), whereas scalar gate
broadcasting in a $107$k network adds finite-capacity compression;
Proposition~\ref{prop:anova}'s joint-block zeroing holds on the frozen
transform-return operator $F\to R$, whereas preceding row convolution
$C^\ell$ ($\ell>1$) and multi-layer depth compose across axes (Supplement
Sec.~VIII); \texttt{Shared} readout \eqref{eq:head} re-exposes unpooled
ports, collapsing the common group to $\mathcal H$ (Supplement Sec.~III-C);
Proposition~\ref{prop:jacobian} analyzes the local fixed-$u$ pre-norm map
without guaranteeing $\nrm{J_{\rm R}}_2<1$ a priori; and \texttt{CGT~Net}'s
Gram block \cite[eq.~(4)]{L24} contracts ports at its spectral sub-layer.
\end{remark}

\begin{table}[t]
\centering
\caption{Theoretical Guarantees and Applicability Scope Across Estimator Classes and Readout Stages.}
\label{tab:scope}
\scriptsize\setlength{\tabcolsep}{2.2pt}\renewcommand{\arraystretch}{1.02}
\begin{tabularx}{\columnwidth}{@{}l l Y@{}}
\toprule
Result & Class / Stage & Exact Guarantee \& Scope Boundary \\
\midrule
Eq.~\eqref{eq:wrvb} & All rules (10-ray) & Exact \texttt{WR-VB} bound on $\E[\nrm{e}_F^2/\mathcal{E}_{\blind}]$; gap mixes suboptimality \& test looseness \\
Thms.~\ref{thm:chain}--\ref{thm:slope} & $G$-equiv.\ rules & Strict $G_1\subset\cdots\subset K$ \& $39$--$53$-DOF slopes; Bayes floor vs.\ finite-capacity gate loss \\
Prop.~\ref{prop:phase-floor}, Cor.~\ref{cor:comp-bound} & All rules ($\delta$) & Phase-jitter floor $1{-}e^{-\sigma_\phi^2}$ \& composite bound $(1{-}\rho)+\rho R_{\mathrm{WR\text{-}VB}}$ \\
Prop.~\ref{prop:anova} & Frozen $F\to R$ & Disjoint supports \& $d_{kj}{=}0$ zeroing on $F\to R$ (row conv $C^\ell$ \& depth compose across axes) \\
Prop.~\ref{prop:minimal} & \texttt{Direct} pre-gate & Realizes $G_m$/$K$ \& min.\ 4-grp/2-layer $\mathcal H$; under \texttt{Shared}, group collapses to $\mathcal H$ \\
Prop.~\ref{prop:jacobian} & Fixed-$u$ local map & Pre-norm partial Jacobian (\texttt{Add} vs.\ \texttt{GateSum}); omits $X^\ell$ feedback (Sec.~\ref{sec:mech}) \\
\texttt{CGT} \cite{L24} & Gram sub-layer & Port-contracting at Gram block; outer real backbone need not preserve $U(8)$ \\
\bottomrule
\end{tabularx}
\end{table}

We next benchmark \texttt{JRP-Mix} against \texttt{WR-VB}, neural and
physical comparators, and verify each mechanism experimentally.

\raggedbottom
\section{Primary Recovery, Extrapolation, and Mechanism Verification}
\label{sec:exp}

\subsection{Experimental Setup, Training Protocol, and Evaluation Design}
\label{sec:setup}
All \texttt{JRP-Mix} models and smooth-Huber comparators train online for
$40{,}000$ AdamW updates at batch size $B=48$ ($1.92\times 10^6$ unique
packets per fit) over $s\in\{0,10,20\}$\,dB using an $82\%/18\%$ mixture of
nominal ($[-60^\circ,60^\circ]$) and wide-azimuth ($[-170^\circ,170^\circ]$)
ten-ray channels, strictly excluding all held-out layouts (the $256$-layout
census, Two-Block~$03$, and $(2,3)$-only pairs). Training minimizes the
SNR-weighted smooth pseudo-Huber objective (\emph{smooth-Huber})
\begin{align}
 \ell_{\mathrm{smooth}}(\widehat H,H;s)
 &=\frac{2\varepsilon}{\sqrt{1+\varepsilon/b(s)}+1},
 \quad \varepsilon=\frac{\nrm{\widehat H-H}_F^2}{4096},
 \label{eq:smooth-loss}\\
 b(s)&=0.08\cdot\tfrac12 P_0 10^{-s/10}+10^{-3},
 \label{eq:smooth-scale}
\end{align}
weighted by $w_\alpha(s)\propto 10^{\alpha s}$ ($\alpha=0.027$), with
$6\%$ linear warmup to $\eta_0=1.2\times 10^{-3}$, cosine decay to
$0.005\eta_0$, weight decay $3\times 10^{-4}$, gradient clipping at $3.0$,
and BF16 forward passes (TF32 off, FP32 loss). \emph{Plain-loss} controls
(Supplement Sec.~XI-A) retain the SNR weight $w_\alpha(s)\,\varepsilon$
without the pseudo-Huber map \eqref{eq:smooth-loss}. Weights follow an
exponential moving average ($\lambda_t=\max(0.0125,1/t)$), exporting the
terminal step-$40{,}000$ EMA checkpoint deterministically with zero
validation selection.

\begin{table*}[t]
\centering
\caption{Primary $10/20$\,dB Blind-Mode Recovery ($\mathrm{NMSE}_{\mathcal{B}}$, dB) on Held-Out $256$-Layout Census and Alt.~03 (Matched Prefixes per Sec.~\ref{sec:setup}; Bold: Unified \texttt{JRP-Mix}; Supplement Tables~III, V, XVII).}
\label{tab:primary}
\scriptsize\setlength{\tabcolsep}{2.4pt}\renewcommand{\arraystretch}{0.96}
\begin{tabular*}{\textwidth}{@{\extracolsep{\fill}}l l r r r r r r@{}}
\toprule
Category & Method ($S$: training seeds) & Params & $10$\,dB Census $\mathcal{B}$ & $10$\,dB Alt.~03 $\mathcal{B}$ & $20$\,dB Census $\mathcal{B}$ & $20$\,dB Alt.~03 $\mathcal{B}$ & $10$\,dB QPSK BER ($N{=}2{,}048/256^\ddagger$) \\
\midrule
Classical & Linear MMSE ($1$-packet) & 0 & $-8.91$ & $-9.39$ & -- & $-17.84$ & $0.11242$ \\
Classical & $4$-Probe Oracle LMMSE ($4\times$ pilots) & 0 & -- & $-16.49$ & -- & $-26.30$ & $0.07674^\dagger$ \\
\midrule
External Neural & Adapted CMixer ($108$k, $S{=}1$) & $107.9$\,k & $-9.27$ & $-9.95$ & -- & $-17.80$ & -- \\
External Neural & Circular-Grid CNN \cite{L60} ($S{=}1$) & $114.2$\,k & $-9.68$ & $-12.01$ & -- & -- & $0.10607^{\dagger\ddagger}$ \\
External Neural & PR-Net \cite{R01} ($S{=}1$) & $1.84$\,M & $-11.77$ & $-12.53$ & $-18.48$ & $-19.68$ & $0.11025^{\dagger\ddagger}$ \\
External Neural & Complex Transformer ($S{=}1$) & $3.71$\,M & $-16.25$ & $-16.68$ & $-22.49$ & $-23.20$ & $0.07124^{\dagger\ddagger}$ \\
External Neural & Adapted CMixer (C-LN, $S{=}1$) & $1.79$\,M & $-16.57$ & $-17.19$ & -- & $-22.73$ & -- \\
External Neural & \texttt{CGT Net} \cite{L24} ($S{=}1$) & $6.53$\,M & $-17.68$ & $-18.09$ & $-24.17$ & $-24.82$ & $0.06925^{\dagger\ddagger}$ \\
External Neural & Adapted CMixer-RMS \cite{L97} ($S{=}3$) & $1.76$\,M & $-19.03$ & $-19.88$ & $-24.60$ & $-26.20$ & $0.06307^\ddagger$ \\
External Neural & Correlation Net ($S{=}1$) & $3.36$\,M & $-20.56$ & $-20.68$ & $-26.84$ & $-27.17$ & $0.05710^{\dagger\ddagger}$ \\
External Neural & Two-Map CNN (Smooth, $S{=}3$) & $3.69$\,M & $-21.40$ & $-21.46$ & $-28.04$ & $-28.26$ & $0.05488^\ddagger$ \\
\midrule
Calibrated Phys. & VarPro (Nominal $L{=}10$) & 0 & $-22.69^\ddagger$ & $-22.69$ & $-33.30^\S$ & $-33.23$ & $0.05314^\ddagger$ \\
Calibrated Phys. & Adaptive-$3$ (Nominal $L{=}10$) & 0 & $-22.89^\ddagger$ & $-22.88$ & $-33.35^\S$ & $-33.27$ & $0.05239^\ddagger$ \\
Calibrated Phys. & \texttt{PLA} \cite{L23} (Hybrid, $774$p) & $0.8$\,k & $-22.99^\ddagger$ & $-22.96$ & $-33.36^\S$ & $-33.27$ & $0.05197^\ddagger$ \\
\rowcolor{refRow}
Lower Bound & \texttt{WR-VB (Joint)} \eqref{eq:wrvb} & -- & $-24.11$ & $-24.11$ & $-34.25$ & $-34.21$ & -- \\
Oracle Link & Perfect-CSI Oracle (BER ref.) & -- & -- & -- & -- & -- & $0.04469^*$ ($0.04631^\ddagger$) \\
\midrule
\rowcolor{heroRow}
\textbf{Proposed ($S{=}10$)} & \textbf{\texttt{JRP-Mix} (Canonical)} & \textbf{$107.4$\,k} & $\mathbf{-22.89}$ & $\mathbf{-22.89}$ & $\mathbf{-32.30}$ & $\mathbf{-32.37}$ & $\mathbf{0.05007}$ ($0.05210^\ddagger$) \\
\midrule
\multicolumn{8}{@{}p{\textwidth}@{}}{\scriptsize Exact $10$-seed \texttt{JRP-Mix} $10$\,dB NMSE: $-22.893$ (census) / $-22.886$\,dB (Alt.~03); recurrence ablations (\texttt{Add}, \texttt{Reset}) appear in Table~\ref{tab:mechanism} (Part~B). Equal-total-energy $4$-probe LMMSE attains $-10.85$\,dB on Alt.~03 (Supplement Table~X). $^\dagger$Alt.~03. $^\ddagger$Matched $N{=}256$ census prefix (matched \texttt{JRP-Mix}: $-22.88$\,dB NMSE, $0.05210$ BER; Oracle BER $0.04631$; $^{\dagger\ddagger}$Alt.~03 $N{=}256$ prefix; paired \texttt{Two-Map}$-$\texttt{JRP-Mix} BER $+0.00281$, $95\%$ CI $[+0.00254,+0.00310]$). $^*$Full $N{=}2{,}048$ Oracle CSI BER (separated from \texttt{WR-VB}, which bounds NMSE only). $^\S$Matched $N{=}128{\times}256$ $20$\,dB census prefix (\texttt{JRP-Mix} $-32.52$\,dB; paired vs.\ VarPro/Adapt.-3/\texttt{PLA}: $+0.781/+0.826/+0.841$\,dB; \texttt{WR-VB} $20$\,dB census CI $[-34.32,-34.17]$).} \\
\bottomrule
\end{tabular*}
\end{table*}

Four comparator classes anchor the benchmark (Supplement Sec.~XI and
Table~III): (i)~\emph{classical LMMSE} ($1$-packet, equal-energy $4$-probe,
and $4\times$-energy $4$-probe oracle); (ii)~\emph{nine external black-box
neural models}, comprising adapted literature architectures (Circular-Grid
CNN \cite{L60}, PR-Net \cite{R01} adapted to single-packet $64\times 8$
mixed-mode inputs, Adapted CMixer \cite{L97} with C-LN or packet-RMS+FiLM,
and Complex Transformer), the prior PR-MIMO baseline (\texttt{CGT~Net}
\cite{L24}), and two author-designed strong lag-correlation comparators
(Correlation~Net and $3$-seed smooth Two-Map~CNN); (iii)~\emph{calibrated
physical solvers} granted exact array and pattern knowledge (nominal
$L{=}10$ VarPro, Adaptive-$3$, and hybrid \texttt{PLA} \cite{L23}); and
(iv)~the exact \texttt{WR-VB~(Joint)} lower bound \eqref{eq:wrvb}.

\emph{Evaluation hierarchy and statistical protocol.}
We test four generalization tiers: (i)~fresh channels on seen layouts
(Alt.~03, Cyclic~$0123$), (ii)~fresh draws from seen layout families
(\texttt{shuffled}, \texttt{balanced4}), (iii)~the strictly held-out
$256$-layout equal-moment $03$ family (\emph{Census}), and (iv)~the
strictly held-out two-mode pair $(2,3)$ (\texttt{pair23}, seen only
individually in four-mode training). Paired contrasts use identical
scene/layout prefixes ($N{=}2{,}048$ confirmatory $10$\,dB census;
$N{=}1{,}024$ $S{=}3$ and $20$\,dB census; $N{=}256/128$ for $10/20$\,dB
physics/BER; $N{=}512$ plain-loss) with $5{,}000$-draw scene-level
bootstrap $95\%$ CIs aggregating all $256$ layouts per scene, while the
$10$-seed \texttt{GateSum}-vs.-\texttt{Add} contrast uses crossed
seed$\times$scene product bootstrapping (Supplement Sec.~IX; Tables~VI,
VIII, XVII).

\subsection{Held-Out Layout Recovery, Extrapolation, and Zero-Shot Mode Pairs}
\label{sec:primary}
Table~\ref{tab:primary} summarizes held-out $256$-layout census and Alt.~03
blind recovery at $10$ and $20$\,dB alongside matched $10$\,dB QPSK BER
($S=10$ confirmatory fits for \texttt{JRP-Mix}; additional controls in
Supplement Tables~IX--X).

\begin{figure*}[t]
 \centering
 \includegraphics[width=0.85\textwidth]{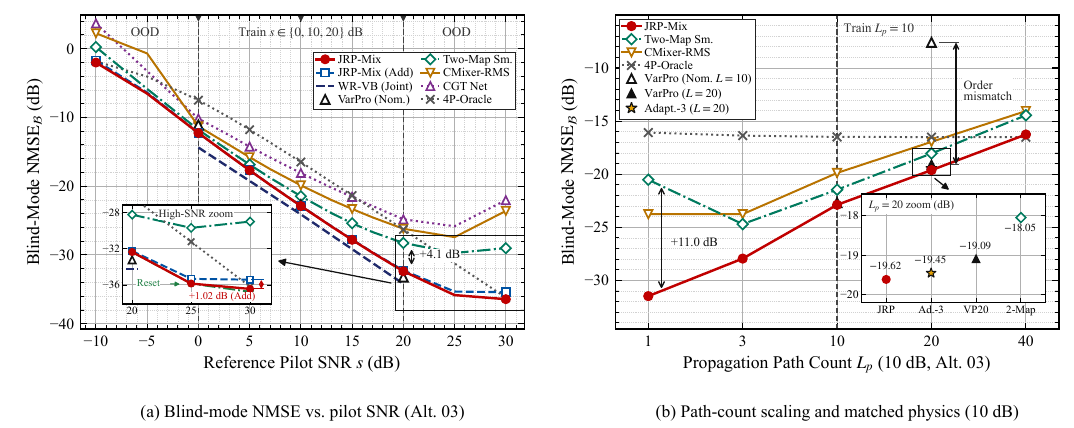}
 \caption{SNR extrapolation and path-count scaling (Alt.~03 blind $\blind$, $10$\,dB unless varied). (a)~Over $-10$ to $+30$\,dB (trained on $\{0,10,20\}$\,dB), \texttt{JRP-Mix} tracks \texttt{WR-VB (Joint)} monotonically ($-2.02$ to $-36.44$\,dB; inset: \texttt{Reset} parity and $+1.02$\,dB over \texttt{Add}), while rivals diverge/rebound. (b)~Across $L_p\in\{1,3,10,20,40\}$ (trained on $L_p=10$), \texttt{JRP-Mix} scales smoothly and beats order-matched $L_p=20$ VarPro ($-19.09$\,dB) and Adaptive-$3$ ($-19.45$\,dB).}
 \label{fig:snr_paths}
\end{figure*}

\begin{table*}[t]
\centering
\caption{Matched $40$k-Step Structural Mechanism, Constructive Physical Bounds, and Recurrence Interventions ($\mathrm{NMSE}_{\mathcal{B}}$ and Paired $\Delta$, dB) on Held-Out $256$-Layout Census ($N{=}1{,}024$; Smooth-Huber Unless Noted; Supplement Tables~IX, X, XV, XIX).}
\label{tab:mechanism}
\scriptsize\setlength{\tabcolsep}{1.6pt}\renewcommand{\arraystretch}{0.96}
\begin{tabular*}{\textwidth}{@{\extracolsep{\fill}}l l c c r r r r@{}}
\toprule
Block & Variant & $S$ & Group (DOF) & $10$\,dB Cen. & $10$\,dB $\Delta$ ($95\%$ CI) & $20$\,dB Cen. & $20$\,dB $\Delta$ \\
\midrule
\multicolumn{8}{@{}l@{}}{\textbf{Part A: Five-Level Contiguous \texttt{Direct} Ladder ($40$k Smooth), Constructive $G_1/G_8$ Physical Bound, \& Non-Contiguous Controls}} \\
\midrule
\rowcolor{refRow}
Direct Ref. & Fine $16{\times}1$ (\texttt{Direct}) & $3$ & $G_1{\cup}G_1J{=}\mathcal{H}$ ($39$) & $-22.794$ & Ref. & $-31.958$ & Ref. \\
Symmetry & $8{\times}2$ Contig.\ (\texttt{Direct}) & $3$ & $G_2{\cup}G_2J$ ($40$) & $-21.196$ & $+1.598$ $[1.57,1.62]$ & $-30.498$ & $+1.460$ \\
Symmetry & $4{\times}4$ Contig.\ (\texttt{Direct}) & $3$ & $G_4{\cup}G_4J$ ($42$) & $-19.209$ & $+3.585$ $[3.55,3.62]$ & $-28.735$ & $+3.224$ \\
Symmetry & $2{\times}8$ Half-Pool (\texttt{Direct}) & $3$ & $G_8{\cup}G_8J$ ($45$) & $-17.392$ & $+5.402$ $[5.35,5.45]$ & $-26.865$ & $+5.093$ \\
Symmetry & $1{\times}16$ Full Pool (\texttt{Direct}) & $3$ & $K$ ($53$) & $-17.396$ & $+5.398$ $[5.35,5.45]$ & $-26.883$ & $+5.075$ \\
Phys.\ Bound & Constructive $G_1$ / $G_8$ Est.$^\ddagger$ & $1$ & $G_1$ / $G_8$ ($39/45$) & $-22.832$/$-22.360$ & $+0.472$ $[0.44,0.50]$ & $-33.357$/$-32.831$ & $+0.526$ \\
Non-Contig.$^*$ & Parity / $4$-Grp / Alt.~$2$-Grp & $3/1/1$ & $\mathcal{H}_{\ii J}$ / $\mathcal{H}$ / $\mathcal{H}$ & $-21.22$/$-22.17$/$-22.10$ & $+1.57$/$+0.63$/$+0.70$ & -- & -- \\
Transport$^*$ & Row / Add.\ / Refl.\ (\texttt{Dir.}) & $1/3/3$ & $\mathcal{H}$ ($d_{kj}$ cut) & $-20.76$/$-21.12$/$-22.72$ & $+2.04$/$+1.67$/$+0.08$ & -- & -- \\
\midrule
\multicolumn{8}{@{}l@{}}{\textbf{Part B: Canonical \texttt{JRP-Mix} (\texttt{Shared+GateSum}) Retrained ($40$k Smooth-Huber), $10$-Seed Frozen, \& Recurrence}} \\
\midrule
\rowcolor{heroRow}
\textbf{Canonical} & \textbf{\texttt{JRP-Mix}} (\texttt{Shared+GateSum}) & \textbf{$3$ ($10$)} & $\mathcal{H}$ (Shared) & $\mathbf{-22.881}$ ($-22.893$) & \textbf{Ref.} & $\mathbf{-32.301}$ & \textbf{Ref.} \\
Transport & Additive ($d_{kj}{=}0$, retrained) & $3$ & $\mathcal{H}$ (no $d_{kj}$) & $-22.221$ & $+0.659$ $[0.63,0.68]$ & $-30.933$ & $+1.369$ \\
Transport & Rank-$1$ Outer (adaptive, retr.) & $3$ & $\mathcal{H}$ (rank-$1$) & $-22.485$ & $+0.396$ $[0.38,0.41]$ & $-31.161$ & $+1.140$ \\
Transport & Reflected ($-d_{kj}$, retrained) & $3$ & $\mathcal{H}$ (full rank) & $-22.821$ & $+0.060$ $[0.05,0.07]$ & $-32.071$ & $+0.231$ \\
Transport & Row-Only (no port, retrained) & $1$ & $\mathcal{H}$ (row-only) & $-22.196$ & $+0.687$ $[0.66,0.72]$ & $-30.995$ & $+1.292$ \\
Symmetry & Half-Pool / Full Pool (retr.) & $1/1$ & $\mathcal{H}$ (capacity) & $-21.94$/$-21.94$ & $+0.94$/$+0.95$ & $-30.65$/$-30.67$ & $+1.64$/$+1.61$ \\
Frozen$^\dagger$ & Frozen $d_{kj}{=}0$/$-d_{kj}$/Pool & $10$ & Fixed $\Theta$ & $-10.0$/$-2.5$/$-16.2$ & $+12.9$/$+20.4$/$+6.7$ & $-14.9$/$-3.9$/$-23.8^\dagger$ & $+17.5$/$+28.5$/$+8.5^\dagger$ \\
Recurrence & \texttt{Add} / \texttt{Reset} vs.\ \texttt{GateSum} & $10/3$ & $\mathcal{H}$ & $-22.859$/$-22.884$ & $+0.034$/$-0.003$ & $-32.179$/$-32.313$ & $+0.122$/$-0.012$ \\
\midrule
\multicolumn{8}{@{}p{\textwidth}@{}}{\scriptsize $^*$Plain-loss ($w_\alpha\varepsilon$, $\alpha{=}0.027$) \texttt{Direct} controls ($N{=}512$ census) paired vs.\ plain-loss Fine \texttt{Direct} ($-22.797$\,dB; Supplement Tables~IX--X). $^\ddagger$Analytically a.e.\ equivariant physical estimator (residual $\le 1.3{\times}10^{-15}$, $1{,}024$ census scenes covering $256$ layouts $4\times$; $\Delta{=}W_8{-}W_1$; MC finite-SNR bound $10\log_{10}(W_8/\texttt{WR-VB})=1.75/1.38$\,dB, one-sided $95\%$ UCL $1.84/1.47$\,dB; Supplement Sec.~XV-F, Table~XIX Part~C). In Part~B, $S{=}1$ controls pair vs.\ Seed-01 \texttt{JRP-Mix} ($-22.883/-32.287$\,dB); \texttt{Add} ($S{=}10$, crossed CI $[+0.023,+0.042]$) and \texttt{Reset} ($S{=}3$, $[-0.010,+0.004]$) pair vs.\ $10$- and $3$-seed \texttt{JRP-Mix}; fixed-$71$-DOF subspaces and auxiliary single-seed controls appear in Supplement Tables~X and~XIX Part~B. $^\dagger$10-seed frozen interventions ($N{=}256^2$ at $10$\,dB; $N{=}1{,}024$ Alt.~03 at $20$\,dB, ref.\ $-32.369$\,dB; Supplement Table~XV).} \\
\bottomrule
\end{tabular*}
\end{table*}

\emph{Decisive gains over external neural receivers.}
The strongest external rival is our $3.69$\,M-parameter Two-Map~CNN~(Smooth)
($S=3$, $10$\,dB spread $[-21.427,-21.371]$\,dB; Supplement Fig.~4(c)). On
the $10$\,dB $256$-layout census, $107.4$k \texttt{JRP-Mix} ($-22.893$\,dB)
beats Two-Map~Smooth ($-21.40$\,dB) by $1.50$\,dB---cutting linear MSE
$29.1\%$ ($1.48$\,dB paired $S{=}3$, CI $[+1.438,+1.530]$) with $34\times$
fewer parameters---widening to $4.26$\,dB ($62.5\%$ MSE drop; $4.11$\,dB
Alt.~03) at $20$\,dB. In Adapted CMixer \cite{L97}, per-site $2\times 2$
complex LayerNorm erases gain contrast ($-16.57$\,dB at $1.79$\,M;
$-9.27$\,dB at $108$k), whereas packet-RMS+FiLM (CMixer-RMS, $1.76$\,M,
$S{=}3$) gains $+2.46$\,dB to $-19.03$\,dB yet still trails \texttt{JRP-Mix}
by $3.86/7.70$\,dB ($10/20$\,dB) due to static axis matrices. Correlation~Net,
\texttt{CGT~Net} ($6.53$\,M), Complex Transformer ($3.71$\,M), PR-Net
($1.84$\,M), and Circular-Grid CNN ($114$k) trail by $2.33$--$13.21$\,dB at
$10$\,dB ($5.46$--$13.82$\,dB on $20$\,dB census; $13.62$\,dB at $10$\,dB incl.\ $108$k CMixer).

\emph{Approaching calibrated physics and \texttt{WR-VB (Joint)}.}
Without dictionaries, pattern tables, or solvers, \texttt{JRP-Mix} beats
$1$-packet LMMSE by $13.98$\,dB on census ($13.50$\,dB Alt.~03),
equal-energy $4$-probe LMMSE ($-10.85$\,dB; Supplement Table~X) by
$12.04$\,dB, and $4\times$-energy $4$-probe Oracle LMMSE ($-16.49$\,dB) by
$6.40$\,dB on Alt.~03. On matched $10$\,dB census prefixes ($-22.88$\,dB),
it beats VarPro by $0.190$\,dB ($[0.098,0.286]$), ties Adaptive-$3$
($-22.89$\,dB), trails \texttt{PLA} ($-22.99$\,dB) by $0.112$\,dB, and sits
within $1.21$\,dB ($1.213$\,dB exact) of numerically evaluated $10$\,dB
\texttt{WR-VB} ($-24.11$\,dB). At $0$\,dB Alt.~03 ($N=512$),
\texttt{JRP-Mix} ($-12.29$\,dB) beats VarPro and \texttt{PLA} by $1.21$ and
$0.34$\,dB. On exact nominal $20$\,dB channels, calibrated physics holds a
$0.78$--$0.84$\,dB matched census edge ($0.80$--$0.84$\,dB Alt.~03), while
full-census \texttt{JRP-Mix} ($-32.30$\,dB) stays within $1.95$\,dB of
numerically evaluated $20$\,dB \texttt{WR-VB} ($-34.25$\,dB), summing
suboptimality and bound looseness (Section~\ref{sec:limits-wrvb}).

\begin{figure*}[t]
 \centering
 \includegraphics[width=0.85\textwidth]{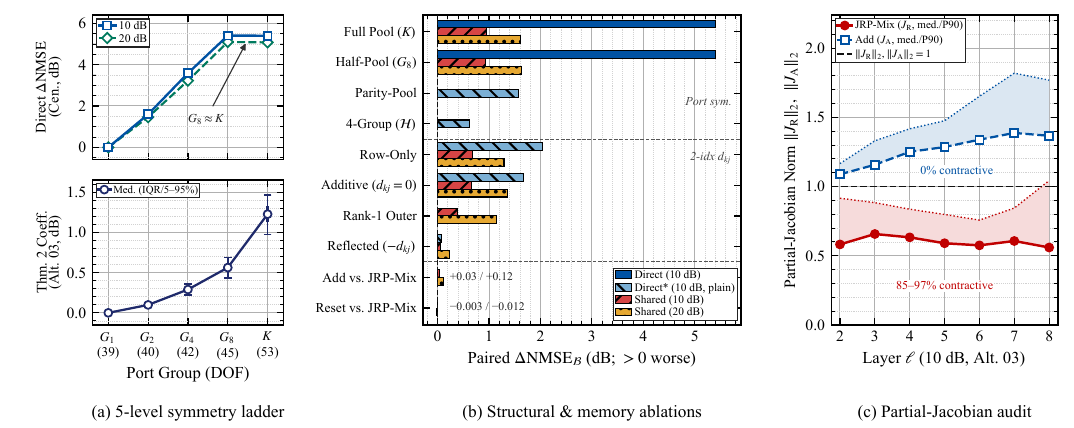}
 \caption{Structural mechanism verification ($256$-layout census). (a)~Five-level contiguous \texttt{Direct} ladder ($S{=}3$, $10/20$\,dB) above Theorem~\ref{thm:slope} slopes ($32{,}768$ scenes; DOF $39,40,42,45,53$). (b)~Retrained ablations on \texttt{Direct} ($10$\,dB; $^*$plain-loss $w_\alpha\varepsilon$) and \texttt{JRP-Mix} (\texttt{Shared}, $10/20$\,dB). (c)~$10$-seed partial-Jacobian norms $\nrm{J_{\rm R}}_2$ vs.\ $\nrm{J_{\rm A}}_2$ ($10$\,dB Alt.~03, med.--P90): \texttt{JRP-Mix} is contractive on $84.9$--$96.6\%$ of sites vs.\ $0\%$ for \texttt{Add}.}
 \label{fig:mechanism}
\end{figure*}

\emph{SNR extrapolation, path scaling, and zero-shot mode pairs.}
Trained solely on $\{0,10,20\}$\,dB, \texttt{JRP-Mix} extrapolates
monotonically over $-10$ to $+30$\,dB (Fig.~\ref{fig:snr_paths}(a)), from
$-2.02$\,dB at $-10$\,dB (beating $4$-probe Oracle LMMSE $-1.84$\,dB while
Two-Map and \texttt{CGT} diverge to $+0.23/+3.67$\,dB) to
$-35.84/-36.44$\,dB at $25/30$\,dB (rivals rebound to
$-29.02/-22.03$\,dB). Across $L_p\in\{1,3,10,20,40\}$ after training at
$L_p=10$ (Fig.~\ref{fig:snr_paths}(b)), \texttt{JRP-Mix} scales from
$-31.49$\,dB ($L_p=1$, avoiding Two-Map's $+10.97$\,dB drop) to
$-16.26$\,dB ($L_p=40$) and beats order-matched $L_p=20$ solvers. Across
$11$ held-out mode-pair and random layouts ($10$\,dB, $N=1{,}024$;
Supplement Table~XVIII Part~A), $10$-seed \texttt{JRP-Mix} reaches
$-22.23$\,dB on unseen inner pair $(2,3)$---beating $1$-seed smooth
Two-Map ($-20.10$\,dB; plain $-19.97$\,dB) by $2.13$\,dB and \texttt{CGT}
($-17.80$\,dB) by $4.43$\,dB---while leading on \texttt{shuffled}
($-22.81$ vs.\ $-21.25$\,dB), reversed $(3,0)$ ($-22.88$\,dB),
\texttt{balanced4} ($\holes$: $-23.35$ vs.\ $-21.37$\,dB), and
Cyclic~$0123$ ($\holes$: $-12.95/-23.55/-32.85$\,dB at $0/10/20$\,dB;
$+4.36$\,dB over Two-Map at $20$\,dB). Opposite-sector pairs ($(0,1)$:
$-22.11$; $(1,2)$: $-22.81$; $(2,3)$: $-22.23$\,dB) outperform one-sided
pairs ($(0,2)$: $-15.50$; $(1,3)$: $-15.34$\,dB), reflecting aperture
observability rather than memorization.

\subsection{Structural Mechanism Verification}
\label{sec:mech}
Table~\ref{tab:mechanism} and Fig.~\ref{fig:mechanism} verify all three
architectural mechanisms through matched $40$k-step smooth-Huber controls
across the $256$ held-out layouts (full per-seed archives in Supplement
Tables~IX, X, XV, and~XIX).

\emph{Port over-symmetrization and constructive finite-SNR bounds.}
Table~\ref{tab:mechanism}~(Part~A) and Fig.~\ref{fig:mechanism}(a) realize
the five contiguous partitions of Theorem~\ref{thm:chain} and
Proposition~\ref{prop:minimal} on \texttt{Direct} ($S=3$; $10$\,dB seed
spread $\le 0.021$\,dB, $20$\,dB $\le 0.086$\,dB): coarsening from $G_1$
($-22.794/-31.958$\,dB) adds $+1.598/+1.460$\,dB ($G_2$),
$+3.585/+3.224$\,dB ($G_4$), and $+5.402/+5.093$\,dB ($G_8$), saturating
at $K$ ($+5.398/+5.075$\,dB). To separate irreducible finite-SNR Bayes
symmetry cost from finite-capacity broadcast compression, our analytically
equivariant physical estimator for $G_1\cup G_1 J$ and $G_8\cup G_8 J$
(a.e.\ proof and numerical audit $\le 1.3\times 10^{-15}$ in Supplement
Sec.~XV-F, Table~XIX Part~C; $1{,}024$ census scenes covering $256$ layouts
$4\times$) attains $W_1=-22.832/-33.357$\,dB and
$W_8=-22.360/-32.831$\,dB, with paired $W_8-W_1=+0.472$\,dB
($[0.444,0.501]$) at $10$\,dB and $+0.526$\,dB ($[0.505,0.549]$) at
$20$\,dB---comparable in scale to Theorem~\ref{thm:slope}'s $+0.562$\,dB
high-SNR Alt.~03 median. Pairing this feasible estimator with
\texttt{WR-VB} gives the population bound
$R(G_8\cup G_8 J)/R_{\mathrm{Bayes}}\le R_{\blind}(\widehat H_{G_8})/B_{\mathrm{WR\text{-}VB}}$,
with $1{,}024$-scene Monte Carlo estimate $1.75$\,dB ($95\%$ CI
$[1.65,1.85]$, one-sided $95\%$ UCL $1.84$\,dB) at $10$\,dB and $1.38$\,dB
($[1.27,1.48]$, UCL $1.47$\,dB) at $20$\,dB. Hence \texttt{Direct}
Half-Pool's $+5.40/+5.09$\,dB loss is dominated by finite-capacity
broadcast compression atop the Bayes floor, corroborated by
$\mathcal H$-minimal partitions ($+0.63/+0.70$\,dB), \texttt{Shared}
Half-/Full-Pool ($+0.94/+0.95$\,dB at $10$\,dB; $+1.64/+1.61$\,dB at
$20$\,dB), and weak realized half-energy ($5.0$--$10.1\%$) and half-gate
($4.3$--$10.3\%$) contrast (Supplement Table~XVII Part~C).

\emph{Two-index interaction transport and single-port erasure.}
In Table~\ref{tab:mechanism}~(Part~B) and Fig.~\ref{fig:mechanism}(b),
because Proposition~\ref{prop:anova}'s exact joint-block zeroing applies to
the frozen transform-return operator $F\to R$---while preceding row
convolution $C^\ell$ ($\ell>1$) and multi-layer depth compose across axes
(Supplement Sec.~VIII)---\emph{retrained} ablations, rather than frozen
sensitivity ($+12.92/+17.48$\,dB for $d_{kj}=0$, $+20.37/+28.52$\,dB for
$-d_{kj}$, $+6.72/+8.52$\,dB pooling), establish causality. Under
retraining on \texttt{JRP-Mix}, removing $d_{kj}$ costs
$+0.659/+1.369$\,dB (\texttt{Additive}) and $+0.687/+1.292$\,dB
(\texttt{Row-Only}), input-adaptive \texttt{Rank-1 Outer} recovers part of
the gap ($+0.396/+1.140$\,dB), and \texttt{Reflected} ($-d_{kj}$) nearly
matches baseline ($+0.060/+0.231$\,dB), confirming the value of
unconstrained input-adaptive two-index interaction $d_{kj}$ (fixed-$71$-DOF
subspaces archived in Supplement Table~XIX Part~B). Single-port erasure
($N=128$; Supplement Table~XVIII Part~B) isolates cross-port transport:
\texttt{Direct} recovers $-2.07/-2.11$\,dB (plain/smooth), drops to
$-0.12/-0.14$\,dB when $d_{kj}=0$ ($>92\%$ linear loss), and hits exact
$0.00$\,dB under \texttt{Row-Only}. Within the \texttt{Shared} readout head
\eqref{eq:head}, zeroing $\delta(Z^L,P)$ under a \texttt{Row-Only} backbone
collapses erased-port recovery from $-2.35$\,dB to exact $0.000$\,dB
($0.00\%$ energy; intact census drops $+21.04$\,dB vs.\ $+21.12$\,dB on
intact \texttt{JRP-Mix}; Supplement Table~XIX Part~B), confirming
$\delta(Z^L,P)$ is the readout head's sole cross-port synthesis path.

\emph{Contractive gated updates and architectural simplicity.}
At identical $107.4$k-param/$572.9$\,M-MAC cost (Table~\ref{tab:mechanism}
Part~B, Fig.~\ref{fig:mechanism}(c)), \texttt{GateSum} consistently refines
\texttt{Add}: $+0.034$\,dB on $10$\,dB census ($9/10$ seeds), $+0.122$\,dB
at $20$\,dB ($10/10$), $+1.02$\,dB at $30$\,dB, and $+0.38$\,dB on
Two-Block~$03$. Trajectory audits (Supplement Table~VII) confirm
Proposition~\ref{prop:jacobian}: $99.7$--$100\%$ of \texttt{GateSum} gates
have $|g|<1$ ($53.5$--$61.3\%$ negative) and $\nrm{J_{\rm R}}_2<1$ on
$84.9$--$96.6\%$ of sites (medians $0.559$--$0.657$), whereas \texttt{Add}
has $\nrm{J_{\rm A}}_2\ge 1$ everywhere (medians $1.088$--$1.387$).
Memoryless \texttt{Reset} ($Z^{\ell-1}\equiv 0$, $S=3$) offers a simple
alternative that beats \texttt{Add} ($3/3$ seeds) and matches
\texttt{GateSum} within $-0.003/-0.012$\,dB ($10/20$\,dB; auxiliary
controls in Supplement Table~X).

\begin{table*}[t]
\centering
\caption{Propagation Mismatch (With Order-Matched and Expanded-Azimuth Physics), Fixed Complex-Pattern Recovery, Static Narrowband 3GPP CDL Transfer, and Link Fidelity ($10$\,dB, Alt.~03; Clear Per-Row Best in Bold; Supplement Tables~XIII, XIX).}
\label{tab:ood}
\scriptsize\setlength{\tabcolsep}{2.8pt}\renewcommand{\arraystretch}{0.96}
\begin{tabular*}{\textwidth}{@{\extracolsep{\fill}}l r c r r c@{}}
\toprule
Domain / Propagation Shift & VarPro (Nom.) & Matched / Exp.\ Phys. & Two-Map Sm.\ ($S{=}3$) & \textbf{\texttt{JRP-Mix}} & QPSK BER (\texttt{JRP}/Ref.) \\
\midrule
Closely Spaced ($0.15^\circ$)$^\ddagger$ & $-21.85$ & -- & $-20.26$ & $\mathbf{-22.59}$ & -- \\
Clustered ($2{\times}5$)$^\ddagger$ & $-20.35$ & -- & $-19.30$ & $\mathbf{-22.30}$ & -- \\
Sector ($[-30^\circ,75^\circ]$)$^\S$ & $-14.44$ & $-22.22$ / $\mathbf{-22.38}$ / $-22.29$ & $-20.78$ & $-22.21$ & -- \\
Wide ($[-170^\circ,170^\circ]$)$^\S$ & $-5.51$ & $-13.76$ (\texttt{WAT-Solver}) & $-13.07$ & $\mathbf{-13.95}$ & $0.179$ / $0.330^\dagger$ \\
Rich Multipath ($L_p{=}20$)$^\ddagger$ & $-7.58$ & $-19.09$ / $-19.45$ & $-18.05$ & $\mathbf{-19.62}$ & -- \\
Two-Block 03$^\ddagger$ & $\mathbf{-19.84}$ & -- & $-15.04$ & $-17.55$ & -- \\
Correlated Noise ($\rho{=}0.6$)$^\ddagger$ & $-22.97$ & -- & $-21.05$ & $-22.27$ & -- \\
Boresight Offset ($\pm 4^\circ$)$^\ddagger$ & $-19.20$ & -- & $-18.47$ & $-19.10$ & -- \\
Element-Pos.\ Jitter ($\lambda/80$)$^\ddagger$ & $-21.71$ & -- & $-20.65$ & $-21.83$ & -- \\
Fixed Complex Pat.\ (ZS / Match.)$^\P$ & $-7.64$ & $\mathbf{-22.94}$ (Cplx.\ VP) & -- / $-21.50^\P$ & $-7.57$ / $-21.99$ & $0.0507$ / $0.0506^\P$ \\
Static Narrowband CDL-C & -- & $-10.21$ ($4$P-LM$^*$) & $-8.27$ & $\mathbf{-10.31}$ & $0.141$ / $0.208^\dagger$ \\
Static Narrowband CDL-D & -- & $\mathbf{-16.65}$ ($4$P-LM$^*$) & $-13.69$ & $-15.18$ & $0.232$ / $0.256^\dagger$ \\
\midrule
\multicolumn{6}{@{}p{\textwidth}@{}}{\textbf{Stale-Combiner Adaptive Gain Retention \eqref{eq:adaptive-gain} ($256$-Action Codebook) \& QPSK BER Under Drift / Coupling (\texttt{JRP-Mix}):}} \\
\multicolumn{6}{@{}p{\textwidth}@{}}{\scriptsize Nominal Alt.~03 / Cyc.~0123: $99.65\%$ / $99.68\%$ (BER $0.05001$); Per-row drift $5^\circ / 15^\circ / 30^\circ$: $98.92\%$ / $93.16\%$ / $76.16\%$ (BER $0.0520$ / $0.0643$ / $0.1072$).} \\
\multicolumn{6}{@{}p{\textwidth}@{}}{\scriptsize Raw coupling $5\% / 10\% / 20\%$: $99.28\%$ / $98.09\%$ / $93.37\%$ (BER $0.0509$ / $0.0560$ / $0.0927$); Linear de-embedding ($C^{-1}$): $99.64\%$ / $99.67\%$ / $99.66\%$ (BER $0.0504$ / $0.0502$ / $0.0505$). $^*$4-Probe Oracle LMMSE. $^\dagger$1-packet LMMSE (Wide BER $0.179$ at $N{=}1{,}024, S{=}10$; $0.181$ on matched $N{=}512, S{=}3$ prefix in Supplement Table~XVII). $^\ddagger$Nominal VarPro evaluated on $N{=}128$ ($N{=}512$ on Two-Block); matched-$N$ \texttt{JRP-Mix}: $L_p{=}20$ $-19.43$, corr $-22.56$ (VarPro CI $[-0.019,+0.844]$ crosses zero, hence unbolded; Adaptive-$3$ $+0.635$\,dB), blocks $-17.77$, offset $-19.19$, jitter $-21.72$\,dB. $^\S$Within $18\%$ wide mix (Sector: box-$80^\circ$ VarPro / Adapt.-3 / \texttt{WAT-Solver}; $L_p{=}20$: order-matched VarPro / Adapt.-3). $^\P$Fixed complex phase $20^\circ\sin(2\theta{+}\phi_m)$ ($N{=}512$): zero-shot \texttt{JRP-Mix} ($-7.57$\,dB, BER $0.130$) vs.\ matched $40$k \texttt{JRP-Mix} ($S{=}3$: $-21.99$\,dB Alt.~03, $-22.03$\,dB Census, BER $0.0507$, GMI $13.245$), matched Two-Map ($S{=}1$: $-21.50$\,dB, BER $0.0526$), and matched complex VarPro ($-22.94$\,dB, BER $0.0506$, GMI $13.231$; Oracle BER $0.04454$; Supplement Table~XIX Part~A).} \\
\bottomrule
\end{tabular*}
\end{table*}

\begin{figure*}[t]
 \centering
 \includegraphics[width=0.85\textwidth]{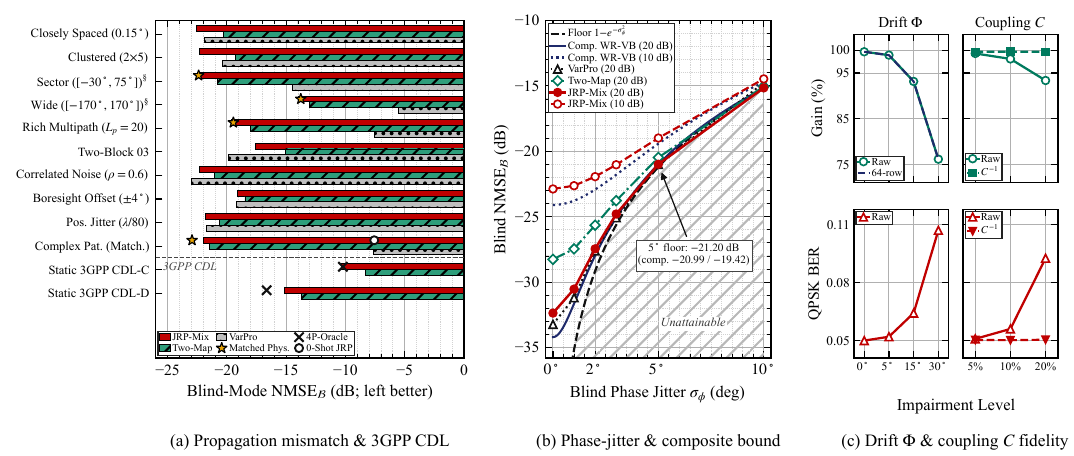}
 \caption{Propagation mismatch, phase-calibration wall, and link impairments ($10$\,dB unless noted, Alt.~03). (a)~Nominal VarPro, matched/expanded physics ($\star$), $4$-probe Oracle LMMSE ($\times$), Two-Map~CNN~(Smooth), and \texttt{JRP-Mix} ($^\S$within $18\%$ wide mix), plus matched vs.\ zero-shot ($\circ$) complex patterns. (b)~Blind phase jitter $\sigma_\phi$ vs.\ oracle floor $1{-}e^{-\sigma_\phi^2}$ (Proposition~\ref{prop:phase-floor}) and composite \texttt{WR-VB} bounds (Corollary~\ref{cor:comp-bound}, attained by optimal scaled outputs $\sqrt{\rho}\,f$ with $\rho{=}e^{-\sigma_\phi^2}$). (c)~Stale-combiner gain \eqref{eq:adaptive-gain} and QPSK BER under drift $\Phi$ ($64$-row law) and raw vs.\ de-embedded ($C^{-1}$) coupling $C$.}
 \label{fig:ood_link}
\end{figure*}

Section~\ref{sec:gen-serv} evaluates mismatch, 3GPP CDL transfer, link
fidelity, and baseband serving.

\section{Propagation Mismatch, 3GPP CDL Transfer, Link Fidelity, and Baseband GPU Serving}
\label{sec:gen-serv}

\subsection{Propagation Shifts and Matched-Prior Physical Diagnostics}
\label{sec:ood}
Table~\ref{tab:ood} and Fig.~\ref{fig:ood_link}(a) evaluate propagation
shifts, hardware perturbations, and static narrowband 3GPP CDL snapshots
(generative parameters in Supplement Table~XIII). We separate the $18\%$
in-mixture wide-azimuth regime ($[-170^\circ,170^\circ]$, spanning the
sector interval under an unseen triangular density) from zero-shot
out-of-distribution shifts ($L_p=20$, clustered, closely spaced,
Two-Block~$03$, correlated noise, boresight/position jitter, and CDL-C/D).
To decouple unknown-mismatch resilience from solver prior assumptions,
Table~\ref{tab:ood} pairs nominal VarPro ($L=10$, $[-60^\circ,60^\circ]$)
with \emph{matched and expanded-prior physical diagnostics}: order-matched
$L_p=20$ VarPro and Adaptive-$3$, box-$[-80^\circ,80^\circ]$ VarPro and
Adaptive-$3$, and the $[-170^\circ,170^\circ]$ Wide-Azimuth Tilted Solver
(\texttt{WAT-Solver}; Supplement Sec.~XI-C).

Three regimes emerge:
(i)~\emph{Zero-shot mismatch and wide azimuth:} On zero-shot $L_p=20$,
$0.15^\circ$ closely spaced, and $2\times 5$ clustered channels, nominal
VarPro drops to $-7.58$, $-21.85$, and $-20.35$\,dB, whereas
\texttt{JRP-Mix} sustains $-19.62$, $-22.59$, and $-22.30$\,dB ($+0.71$ to
$+11.84$\,dB matched); on in-mixture wide $[-170^\circ,170^\circ]$ and
sector $[-30^\circ,75^\circ]$ channels, nominal VarPro collapses to $-5.51$
and $-14.44$\,dB vs.\ $-13.95$ and $-22.21$\,dB for \texttt{JRP-Mix}.
(ii)~\emph{Matched and expanded priors:} Granting exact $L_p=20$ lifts
VarPro to $-19.09$\,dB (Adaptive-$3$: $-19.45$\,dB) at $150.4$\,ms CPU, yet
zero-shot \texttt{JRP-Mix} (trained at $L_p=10$) still leads by $0.525$\,dB
($[0.461,0.591]$) over VarPro and $0.163$\,dB ($[0.111,0.219]$) over
Adaptive-$3$. On wide $[-170^\circ,170^\circ]$ channels---bounded by
front/rear aliasing $\sin(\pi-\theta)=\sin\theta$---\texttt{JRP-Mix}
($-13.95$\,dB, BER $0.179$) edges out \texttt{WAT-Solver} ($-13.76$\,dB,
BER $0.182$, $95.9$\,ms med.\ / $1{,}020$\,ms max CPU) by $0.182$\,dB. On
sectors, box-$80^\circ$ VarPro ($-22.22$\,dB) and \texttt{WAT-Solver}
($-22.29$\,dB) tie \texttt{JRP-Mix} ($-22.21$\,dB), while Adaptive-$3$
edges ahead at $-22.38$\,dB ($+0.174$\,dB, $45.0$\,ms CPU).
(iii)~\emph{Exact-manifold and correlated-noise regimes:} VarPro retains a
clear edge on Two-Block~$03$ ($-19.84$ vs.\ matched $-17.77$\,dB,
$+2.069$\,dB), Adaptive-$3$ leads by $+0.635$\,dB under correlated noise
($\rho=0.6$; VarPro's $+0.412$\,dB CI $[-0.019,+0.844]$ crosses zero), and
boresight ($\pm 4^\circ$) and $\lambda/80$ jitter match within $0.01$\,dB.
Across all $11$ real-pattern domains, \texttt{JRP-Mix} beats $3$-seed
Two-Map~Smooth by $0.63$--$3.00$\,dB.

\subsection{Static Narrowband 3GPP CDL Transfer, Link Fidelity, and Calibration Walls}
\label{sec:link}
\begin{table*}[t]
\centering
\caption{Part~A: Exclusive-Idle Same-Hardware Accuracy--Latency--Memory Comparison (A100-SXM4-40GB FP32, TF32 Off; Xeon 8352M 1T). Part~B: Full Host Isolated Subframe Inference vs.\ Single-Queue Stochastic FIFO Arrivals (\texttt{JRP-Mix}).}
\label{tab:serving}
\scriptsize\setlength{\tabcolsep}{2.4pt}\renewcommand{\arraystretch}{0.96}
\begin{tabular*}{\textwidth}{@{\extracolsep{\fill}}l r r r r r r r@{}}
\toprule
\multicolumn{8}{@{}l@{}}{\textbf{Part A: Uniform Device-Resident Comparison (Raw CUDA Graph vs.\ Same-Level \texttt{torch.compile} Graph \& Peak B1 VRAM)}} \\
\midrule
Receiver (Execution Path) & Params & MACs/pkt & $10$\,dB Blind $\mathcal{B}$ & Raw B1 P50 & \textbf{Compiled / CPU B1 P50} & Dev.\ B32 Tput & B1 Peak MB \\
\midrule
\rowcolor{heroRow}
\textbf{\texttt{JRP-Mix} (Prepared + Triton Fused)} & \textbf{$107.4$\,k} & \textbf{$572.9$\,M} & $\mathbf{-22.89}$ & $2.705$\,ms & \textbf{$0.687$\,ms$^\star$} & \textbf{$7{,}187$\,pkt/s$^\star$} & $\mathbf{11.7}$\,MB$^\star$ \\
\texttt{JRP-Mix} (Prepared Weight-Packed) & $107.4$\,k & $572.9$\,M & $-22.89$ & $2.705$\,ms & $0.822$\,ms$^\star$ & $7{,}023$\,pkt/s$^\star$ & -- \\
\texttt{JRP-Mix} (Uniform Compile) & $107.4$\,k & $572.9$\,M & $-22.89$ & $2.705$\,ms & $1.277$\,ms & $5{,}630$\,pkt/s & $10.7$\,MB \\
\texttt{JRP-Mix (Reset)} (Uniform Compile) & $107.4$\,k & $572.9$\,M & $-22.88$ & $2.669$\,ms & $1.262$\,ms & $5{,}830$\,pkt/s & $10.7$\,MB \\
Two-Map CNN (Smooth, $S{=}3$) & $3.69$\,M & $486.0$\,M & $-21.40$ & $2.052$\,ms & $1.160$\,ms & $8{,}344$\,pkt/s & $26.3$\,MB \\
Adapted CMixer-RMS ($S{=}3$) & $1.76$\,M & $1{,}681$\,M & $-19.03$ & $2.952$\,ms & $1.841$\,ms & $2{,}118$\,pkt/s & $21.3$\,MB \\
Complex Transformer & $3.71$\,M & $455.1$\,M & $-16.25$ & $1.351$\,ms & $0.842$\,ms & $10{,}481$\,pkt/s & $24.5$\,MB \\
\texttt{CGT Net} \cite{L24} & $6.53$\,M & $2{,}457$\,M & $-17.68$ & $3.987$\,ms & $3.839$\,ms & $723$\,pkt/s & $198.9$\,MB \\
PR-Net \cite{R01} & $1.84$\,M & $25.6$\,M & $-11.77$ & $0.344$\,ms & $0.284$\,ms & $18{,}097$\,pkt/s$^*$ & $19.8$\,MB \\
VarPro ($L{=}10$ / $L{=}20$, Xeon 1T) & 0 & -- & $-22.69$ / $-19.09^\dagger$ & -- & $44.9$ / $150.4$\,ms & -- & -- \\
\texttt{WAT-Solver} (Wide, Xeon 1T) & 0 & -- & $-13.76^\ddagger$ & -- & $95.9$\,ms (max $1{,}020$) & -- & -- \\
\midrule
\multicolumn{8}{@{}l@{}}{\textbf{Part B: Isolated Subframe Inference vs.\ Single-Queue Stochastic FIFO Arrivals (Full Host Path, \texttt{JRP-Mix} Fused)}} \\
\midrule
Workload / Scheduling Policy & Offered Rate & Queue P99 & Resp.\ P50 & Resp.\ P99 & Throughput & Share $\le 2$\,ms & Regime \\
\midrule
\rowcolor{refRow}
Isolated B1 (Host Rx / Full Rx+Det) & Sync.\ B1 & $0.00$\,ms & $0.853$/$0.946$\,ms & $\mathbf{0.931}$/$1.047$\,ms & $1{,}172$/$1{,}054$\,pkt/s & $\mathbf{100.0\%}$ & Max $1.21$/$1.13$\,ms \\
Poisson $250$\,pkt/s ($4$ users, $1$-disp., Rx) & $250$\,pkt/s & $2.74$\,ms & $1.54$\,ms & $3.97$\,ms & $252$\,pkt/s & $75.4\%$ & Queue+host \\
Poisson $500$\,pkt/s ($4$ users, $1$-disp., Rx) & $500$\,pkt/s & $3.35$\,ms & $1.36$\,ms & $4.37$\,ms & $489$\,pkt/s & $73.2\%$ & Queue-bound \\
Poisson $1{,}000$\,pkt/s ($32$ users, $1$-disp., Rx) & $1{,}000$\,pkt/s & $10.20$\,ms & $3.22$\,ms & $11.10$\,ms & $980$\,pkt/s & $29.0\%$ & Queue-bound \\
Poisson $1{,}000$\,pkt/s ($32$ users, bounded, Rx) & $1{,}000$\,pkt/s & $1.95$\,ms & $2.31$\,ms & $3.91$\,ms & $986$\,pkt/s & $34.7\%$ & Queue-bound \\
Burst-$8$ $1{,}000$\,pkt/s ($32$ users, bounded, Rx) & $1{,}075$\,pkt/s & $4.03$\,ms & $2.49$\,ms & $6.24$\,ms & $1{,}076$\,pkt/s & $0.0\%$ & Queue-bound \\
Burst-$8$ $1{,}000$\,pkt/s ($32$ users, ready, Rx+Det) & $1{,}075$\,pkt/s & $6.23$\,ms & $3.09$\,ms & $8.91$\,ms & $1{,}074$\,pkt/s & $0.0\%$ & Queue-bound \\
\midrule
\multicolumn{8}{@{}p{\textwidth}@{}}{\scriptsize Part~A benchmarks all GPU models under identical \texttt{torch.compile(fullgraph=True, dynamic=False, backend="inductor")} plus explicit CUDA graph replay on an exclusive-idle A100-SXM4-40GB (max FP32 diffs $\le 5.0\times 10^{-6}$ at B1 and $\le 9.1\times 10^{-6}$ at B32); B32 throughputs are device-timed (fused Host Rx B32 is $6{,}917$\,pkt/s). CPU physics rows reflect single-thread SciPy Xeon execution (different hardware/software tier). \texttt{JRP-Mix (Add)} achieves near-identical timing ($0.691$\,ms fused / $0.821$\,ms prepared / $1.242$\,ms compiled; full $24$-workload archive in Supplement Tables~XI--XII, XVI, XIX). $^\star$Isolated $12{,}288$-call B1 boundaries for fused \texttt{JRP-Mix}: Device P50/P99/max $0.687/0.689/0.704$\,ms ($100.0\%$ [$0/12{,}288$ misses] $\le 1.0$\,ms; isolated fused peak VRAM $11.7$\,MB / $9.5$\,MB steady vs.\ $10.7$\,MB uniform compile); Host Rx P50/P99/max $0.853/0.931/1.208$\,ms ($100.0\%\le 2.0$\,ms); Host Rx+Det P50/P99/max $0.946/1.047/1.128$\,ms ($100.0\%\le 2.0$\,ms). $^*$PR-Net uses eager/compiled fallback at B32 (Cholesky blocks graph capture; raw eager $23{,}753$\,pkt/s). $^\dagger$Matched $L_p{=}20$ blind NMSE. $^\ddagger$Wide $[-170^\circ,170^\circ]$ blind NMSE.} \\
\bottomrule
\end{tabular*}
\end{table*}

Evaluated zero-shot on static narrowband ($t=0$, $0$\,Hz) 3GPP~TR~38.901
CDL snapshots (Table~\ref{tab:ood}), \texttt{JRP-Mix} reaches $-10.31$\,dB
on NLOS CDL-C (beating $4$-probe Oracle LMMSE $-10.21$\,dB and Two-Map
$-8.27$\,dB) and $-15.18$\,dB on LOS CDL-D ($+5.22$\,dB over $1$-packet
LMMSE; Oracle $-16.65$\,dB). Open-loop $8$-stream QPSK BER is higher on
CDL-D ($0.232$) than CDL-C ($0.141$) despite lower NMSE because CDL-D
concentrates $95.77\%$ of power in its rank-$1$ LOS mode
($\sigma_2/\sigma_1=-15.78$\,dB vs.\ $61.09\%$, $-4.90$\,dB in CDL-C;
Supplement Table~XIX Part~D), dropping eigenmodes~$2$--$5$ by
$5.8$--$9.6$\,dB and pinning $6/8$ streams to $1.61$--$2.40$\,dB
post-LMMSE SINR (raising even Oracle BER to $0.0890$ vs.\ $0.0839$ and
amplifying errors in the $4.2\%$ non-LOS subspace).

\emph{Downstream QPSK BER and receiver-realizable $s=1$ GMI.}
On nominal $10$\,dB channels (Table~\ref{tab:primary}; full matched CI and
GMI receipts in Supplement Table~XVII), \texttt{JRP-Mix} halves $1$-packet
LMMSE BER on census ($0.05007$ vs.\ $0.11242$; Oracle $0.04469$). On
matched census prefixes, \texttt{JRP-Mix} achieves $0.05210$ BER and
$13.183$\,bits/channel use receiver-realizable $s=1$ plug-in GMI (vs.\
$13.023$\,bits Two-Map~Smooth; \texttt{Reset} $0.05212$), beating
Two-Map~Smooth (paired $+0.00281$), CMixer-RMS, VarPro, and Adaptive-$3$
in BER while tying \texttt{PLA}. This link advantage holds at $0$\,dB
Alt.~03 ($0.1050$ vs.\ VarPro $0.1238$, \texttt{PLA} $0.1109$), wide
azimuth ($0.179$ at $N{=}1{,}024$ vs.\ VarPro $0.345$; matched $N{=}512$
$0.181$ vs.\ Two-Map $0.190$), and CDL-C/D ($0.141/0.232$ vs.\ Two-Map
$0.158/0.243$).

\emph{Matched complex-pattern recovery vs.\ universal phase-jitter wall.}
Deterministic complex-pattern distortion
($p_m(\theta)=g_m(\theta)\allowbreak e^{\ii 20^\circ\sin(2\theta+\phi_m)}$)
contrasts sharply with uncalibrated random phase jitter. Zero-shot
real-trained \texttt{JRP-Mix} drops to $-7.57$\,dB (BER $0.130$, matching
mismatched VarPro $-7.64$\,dB/$0.131$), but matched $40$k training ($S{=}3$;
Table~\ref{tab:ood}, Supplement Table~XIX Part~A) restores $-21.99$\,dB
Alt.~03 ($-22.03$\,dB Census, BER $0.0507$, receiver-realizable GMI
$13.245$ bits)---beating $34\times$-larger matched Two-Map~Smooth
($-21.50$\,dB, BER $0.0526$, paired $-0.49$\,dB $[-0.57,-0.41]$) and
matching complex VarPro ($-22.94$\,dB, BER $0.0506$, GMI $13.231$) in link
fidelity; calibration fine-tuning from nominal weights recovers
$-20.69$\,dB (BER $0.0526$) with $1.7\%$ of pretraining samples ($32{,}768$
packets, $3.9$\,min; schedules in Supplement Table~XIX Part~A). Conversely,
random blind phase jitter $\delta_m\sim\mathcal N(0,\sigma_\phi^2)$
(Fig.~\ref{fig:ood_link}(b), Supplement Table~XVI Part~A; per-row agrees
within $0.10$\,dB) follows Proposition~\ref{prop:phase-floor} and
Corollary~\ref{cor:comp-bound}: at $10$\,dB, \texttt{JRP-Mix} sits
$0.43$\,dB above the $5^\circ$ composite bound ($-18.99$ vs.\ $-19.42$\,dB)
and hits $-14.46$\,dB at $10^\circ$ (composite $-14.72$\,dB, tying VarPro
$-14.43$\,dB); at $20$\,dB, $\sigma_\phi=2^\circ$ narrows VarPro's edge to
$0.15$\,dB ($-27.61$ vs.\ $-27.46$\,dB), and at $5^\circ$ both
\texttt{JRP-Mix} ($-20.99$\,dB, $N{=}1{,}024$) and VarPro ($-21.01$\,dB,
$N{=}512$) sit within $1$\,SE ($\approx 0.19$\,dB) of the analytical
scaled expectation ($-20.88$\,dB) near the $-20.99$\,dB composite wall
(joint $\pm 0.5$\,dB/$5^\circ$ error: $-17.62$ vs.\ Two-Map $-17.15$\,dB).

\emph{Adaptive beamforming, phase drift, and mutual coupling.}
Across the $16\times 16=256$-action balanced codebook
\eqref{eq:adaptive-gain} (Fig.~\ref{fig:ood_link}(c), Supplement
Sec.~XII-B), \texttt{JRP-Mix} retains $99.65\%$ adaptive gain on Alt.~03
($N{=}2{,}048, S{=}10$; $99.66\%$ matched $S{=}3$ with \texttt{Reset},
ahead of Two-Map $99.52\%$ and CMixer-RMS $99.32\%$) and $99.68\%$ on
Cyclic~$0123$. Per-row phase drift $\Phi$ matches our $64$-row law
($98.92\%$, $93.16\%$, and $76.16\%$ at $5^\circ$, $15^\circ$, and
$30^\circ$ vs.\ $76.13\%$ predicted), while post-switch mutual coupling
$C$ ($99.28\%$, $98.09\%$, and $93.37\%$ raw at $5\%$, $10\%$, and $20\%$)
is restored to $99.64\%$, $99.67\%$, and $99.66\%$ (BER
$0.0504/0.0502/0.0505$) by linear de-embedding
$C\mathcal P_d(C^{-1}\widehat F)$ (SNR-tag sweeps in Supplement Table~XIX
Part~D).

\begin{remark}[Physical Prior, Calibration, and Narrowband Scope]\label{rem:physics}
Calibrated solvers hold an edge on exact known manifolds ($20$\,dB nominal,
Two-Block~$03$, correlated-noise Adaptive-$3$), whereas \texttt{JRP-Mix}
leads mismatch regimes at $65\times$--$219\times$ lower runtime (A100 vs.\
1T Xeon CPU). Fixed complex-pattern distortion recovers via matched or
calibration training at $10$\,dB, whereas random blind phase jitter imposes
the wall \eqref{eq:compfloor} and $20\%$ coupling requires linear
de-embedding; wideband OFDM, Doppler, and complex-valued readout templates
for high-SNR complex patterns remain key future directions.
\end{remark}

\subsection{Baseband GPU Inference, Compiler Fairness, and Multi-User Queuing Boundaries}
\label{sec:serving}
\begin{figure*}[t]
 \centering
 \includegraphics[width=0.85\textwidth]{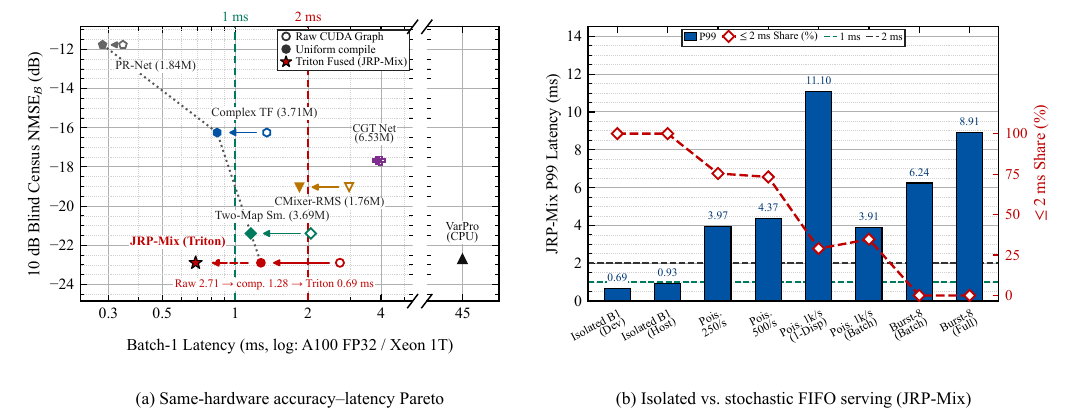}
 \caption{Baseband GPU serving and AI-RAN queuing (exclusive-idle A100-SXM4-40GB FP32, TF32 off). (a)~Same-hardware Pareto separating uniform \texttt{torch.compile} CUDA graphs (solid) from raw graphs (open) and Triton-fused \texttt{JRP-Mix} ($\star$, $0.687$\,ms, $1.86\times$ over compiled), with Xeon VarPro on the broken axis. (b)~Dual-axis P99 latency (left; $1/2$\,ms targets dashed) and $\le 2$\,ms share (right): isolated Device B1 clears $1$\,ms at $100\%$ (max $0.70$\,ms), Host Rx clears $1$\,ms at P99 ($0.93$\,ms) and $2$\,ms at $100\%$ (max $1.21$\,ms), and Host Rx+Det clears $2$\,ms at $100\%$ (P99 $1.05$\,ms), while single-queue FIFO hits $3.91$--$11.10$\,ms P99.}
 \label{fig:serving}
\end{figure*}

Table~\ref{tab:serving} and Fig.~\ref{fig:serving} pair an exclusive-idle
A100-SXM4-40GB FP32 (TF32 off) comparison with isolated subframe serving
and single-queue FIFO queuing ($100$ warmups, $12{,}288$ isolated calls per
boundary, $5$ arrival traces; Supplement Sec.~XII-D, Tables~XI--XII, XVI,
XIX).

\emph{Compact footprint, execution progression, and compiler fairness.}
\texttt{JRP-Mix} cuts parameters $16\times$--$61\times$ ($107.4$k) and
uniform-compile B1 peak VRAM $2.5\times$--$18.6\times$ ($10.7$\,MB
compiled / $11.7$\,MB fused vs.\ $26.3$\,MB Two-Map and $198.9$\,MB
\texttt{CGT}; Table~\ref{tab:serving} Part~A, Fig.~\ref{fig:serving}(a)).
Across its optimization progression (Supplement Table~XIX Part~D),
device-resident B1 latency falls from $2.705$\,ms (Raw Eager Graph) $\to$
$1.277$\,ms (Uniform \texttt{torch.compile} CUDA graph; Supplement Table~XI
Original $1.321$\,ms) $\to$ $0.822$\,ms (Prepared Weight-Packed,
$1.55$--$1.61\times$) $\to$ $0.687$\,ms (Prepared+Triton Fused,
$1.86$--$1.92\times$ over compiled, $3.94\times$ over raw eager, parity
$6.57\times 10^{-7}$). At B1, Triton-fused \texttt{JRP-Mix} runs
$1.69\times$ faster than compiled Two-Map~Smooth ($1.160$\,ms) and
$65\times$--$219\times$ faster than 1T Xeon CPU SciPy VarPro
($44.9$--$150.4$\,ms) or \texttt{WAT-Solver} ($95.9$\,ms med.\ /
$1{,}020$\,ms max; cross-tier benchmark). Because \texttt{JRP-Mix} executes
$572.9$\,M MACs/packet vs.\ $486.0$\,M for cuDNN-backed Two-Map~Smooth,
Two-Map keeps a slight edge under identical uniform \texttt{torch.compile}
at B1 ($1.160$ vs.\ $1.277$\,ms; \texttt{Reset} $1.262$\,ms) and in
device-timed B32 throughput ($8{,}344$ vs.\ $7{,}187$\,pkt/s fused; Host Rx
B32 is $6{,}917$\,pkt/s).

\emph{Isolated three-boundary latency vs.\ multi-user FIFO queuing.}
Across all $12{,}288$ isolated B1 calls per path, Triton-fused
\texttt{JRP-Mix} separates compute from host transfers cleanly:
(i)~\emph{Device B1} clears $1.0$\,ms at $100.0\%$ ($0/12{,}288$ misses;
P50 $0.687$\,ms, P99 $0.689$\,ms, max $0.704$\,ms); (ii)~\emph{Host Rx B1}
clears $1.0$\,ms at P99 ($0.931$\,ms; P50 $0.853$\,ms, $1{,}172$\,pkt/s)
and $2.0$\,ms at $100.0\%$ ($0/12{,}288$ misses; max $1.208$\,ms); and
(iii)~\emph{Host Rx+Det B1} clears $2.0$\,ms at $100.0\%$ ($0/12{,}288$
misses; P50 $0.946$\,ms, P99 $1.047$\,ms, max $1.128$\,ms, $1{,}054$\,pkt/s;
B8 Host Rx: $1.693/1.738$\,ms, $4{,}718$\,pkt/s, $99.9\%\le 2$\,ms). Under
single-queue FIFO traffic (Table~\ref{tab:serving} Part~B,
Fig.~\ref{fig:serving}(b)), queuing and host dispatch dominate tails:
$250$\,pkt/s Poisson yields $3.97$\,ms P99 ($75.4\%\le 2$\,ms, above ideal
$M/D/1$ $\approx 2.13$\,ms due to host wakeup/dispatch), rising to
$4.37$\,ms at $500$\,pkt/s and $3.91/6.24$\,ms ($34.7\%/0.0\%$) at
$1{,}000$\,pkt/s Poisson/burst-$8$ under \texttt{bounded} batching (cutting
burst P99 $11\times$--$13\times$; Rx+Det burst-$8$: $8.91$\,ms
\texttt{ready}, $9.49$\,ms \texttt{bounded}).

\begin{remark}[Compiler Fairness and AI-RAN Deployment Architecture]\label{rem:serving}
Sub-millisecond B1 latency pairs static packing ($0.822$\,ms) with Triton
fusion ($0.687$\,ms); under uniform \texttt{torch.compile} and at B32,
cuDNN Two-Map stays slightly faster while \texttt{JRP-Mix} delivers
$1.50/4.26$\,dB higher blind accuracy and $2.5\times$--$18.6\times$ lower
B1 VRAM. Meeting $\le 2$\,ms multi-user tails under bursts requires native
zero-copy queuing, persistent kernels, multi-stream/GPU scheduling, or
pipelined FPGA/ASIC accelerators rather than a Python-dispatched FIFO; RF
switching, fronthaul, and over-the-air trials remain outside this study.
\end{remark}

\section{Conclusion}
\label{sec:conclusion}
Single-packet blind-mode recovery in PR-MIMO is governed structurally by
preserving transmit-port distinguishability and enabling non-separable
cross-axis transport rather than model scale. Deriving an exact
weighted-risk variational bound (\texttt{WR-VB}), a strict five-level
port-equivariance chain ($G_1\subset\cdots\subset K$) with $39$--$53$-DOF
slopes, constructive finite-SNR $G_1/G_8$ bounds, and the composite
phase-jitter wall led to \texttt{JRP-Mix}---a $107{,}361$-parameter pure
black-box receiver pairing flat Di\c{t}\u{a} unitaries with signed
two-index gating whose ANOVA interaction governs joint row--port transport
across the frozen transform-return operator $F\to R$. Across $256$ held-out
layouts, unseen mode pairs, SNR/path extrapolation, propagation mismatch,
complex patterns, and static narrowband 3GPP CDL snapshots,
\texttt{JRP-Mix} decisively outperforms $16\times$--$61\times$-larger
neural rivals and order-matched $20$-path solvers with lower BER, higher
receiver-realizable GMI, $99.65\%$ adaptive gain retention, and
sub-millisecond A100 latency ($0.687$\,ms device; $0.931$\,ms host Rx P99).
Future work includes wideband OFDM and Doppler extensions, complex-valued
readout templates with online RF phase calibration and over-the-air
coupling trials, and zero-copy multi-stream GPU or FPGA/ASIC baseband
pipelines for sub-$2$\,ms multi-user queuing deadlines.

\FloatBarrier
\bibliographystyle{IEEEtran}
\renewcommand{\IEEEbibitemsep}{0pt plus 0.2pt}
\bibliography{References}
\end{document}